\newif\ifpreprint
\preprinttrue 

\ifpreprint
\documentclass[journal=jctcce,manuscript=article]{achemso}
\else
\documentclass[journal=jctcce,manuscript=article,layout=twocolumn]{achemso}
\fi
\usepackage{amssymb}

\usepackage{graphicx}
\usepackage{dcolumn}
\usepackage{bm}

\usepackage{appendix}
\usepackage{lipsum}
\usepackage[table,xcdraw]{xcolor}
\usepackage{multirow}
\usepackage{soul}
\usepackage{simpler-wick}
\usepackage{chemformula}
\usepackage{xr}
\usepackage{hhline}
\usepackage{braket}
\usepackage[]{cleveref}
\usepackage{listings}
\usepackage{booktabs}
\usepackage{array}
\usepackage{siunitx}
\usepackage{threeparttable}
\usepackage{xcolor}
\usepackage{xspace}
\usepackage[version=4]{mhchem}
\usepackage{anyfontsize}
\fontsize{9}{11}\selectfont

\crefformat{equation}{#2eq~#1#3}

\newcommand{\adj}{^{\dagger}}

\definecolor{goodorange}{RGB}{225,125,0}
\definecolor{goodgreen}{RGB}{0,125,0}
\definecolor{goodred}{RGB}{220,50,25}
\definecolor{goodblue}{RGB}{25,25,150}

\usepackage[normalem]{ulem}

\newcommand{\note}[2]{
\ifthenelse{\equal{#1}{F}}{
\colorbox{goodorange}{\textcolor{white}{\footnotesize \fontfamily{phv}\selectfont #1}}
    \textcolor{goodorange}{{\footnotesize \fontfamily{phv}\selectfont #2}}\xspace
}{}
\ifthenelse{\equal{#1}{S}}{
\colorbox{goodblue}{\textcolor{white}{\footnotesize \fontfamily{phv}\selectfont #1}}
    \textcolor{goodblue}{{\footnotesize \fontfamily{phv}\selectfont #2}}\xspace
}{}
\ifthenelse{\equal{#1}{Z}}{
\colorbox{goodgreen}{\textcolor{white}{\footnotesize \fontfamily{phv}\selectfont #1}}
    \textcolor{goodgreen}{{\footnotesize \fontfamily{phv}\selectfont #2}}\xspace
}{}
\ifthenelse{\equal{#1}{K}}{
\colorbox{goodred}{\textcolor{white}{\footnotesize \fontfamily{phv}\selectfont #1}}
    \textcolor{goodred}{{\footnotesize \fontfamily{phv}\selectfont #2}}\xspace
}{}
}

\lstdefinestyle{mystyle}{
    backgroundcolor=\color{backcolour},   
    commentstyle=\color{codegreen},
    keywordstyle=\color{magenta},
    numberstyle=\tiny\color{codegray},
    stringstyle=\color{codepurple},
    basicstyle=\ttfamily\footnotesize,
    breakatwhitespace=false,         
    breaklines=true,                 
    captionpos=b,                    
    keepspaces=true,                 
    numbers=left,                    
    numbersep=5pt,                  
    showspaces=false,                
    showstringspaces=false,
    showtabs=false,                  
    tabsize=2
}

\ifpreprint
\else

\makeatletter
\let\l@addto@macro\relax
\makeatother
\usepackage[fontsize=9pt]{scrextend}
\fi


\usepackage{etoolbox}
\usepackage[bottom]{footmisc}
\makeatletter
\patchcmd{\acs@address@list@auxii}
  {\acs@author@fnsymbol{\acs@affil@marker@cnt}%
   \@nameuse{@altaffil@\@roman\@tempcnta}\par}
  {}{}
  {\PackageError{current-address}{Cannot move achemso alternate affiliations}{Check the achemso title macros.}}
\g@addto@macro\acs@maketitle@extras@hook{%
  \begingroup
    \renewcommand{\thefootnote}{\acs@author@fnsymbol{\c@footnote}}%
    \@tempcnta\acs@affil@cnt
    \@tempcntb\z@
    \acs@affil@alt@list
  \endgroup
}
\makeatother

\title{Simulating X-ray transient absorption spectroscopy with EOM-DSRG: theory, near-exact benchmarks, and ultrafast dynamics}

\author{Shuhang Li}
\email{shuhangli98@gmail.com}
\altaffiliation{Current address: Department of Chemistry, Columbia University, New York, New York 10027, United States}
\affiliation{Department of Chemistry and Cherry Emerson Center for Scientific Computation, Emory University, Atlanta, Georgia 30322, United States}
\author{Zijun Zhao}
\affiliation{Department of Chemistry and Cherry Emerson Center for Scientific Computation, Emory University, Atlanta, Georgia 30322, United States}
\author{Kevin Marin}
\affiliation{Department of Chemistry and Cherry Emerson Center for Scientific Computation, Emory University, Atlanta, Georgia 30322, United States}
\author{Francesco A. Evangelista}
\email{francesco.evangelista@emory.edu}
\affiliation{Department of Chemistry and Cherry Emerson Center for Scientific Computation, Emory University, Atlanta, Georgia 30322, United States}
\begin{document}

\begin{tocentry}
\centering
\includegraphics[height=1.75in]{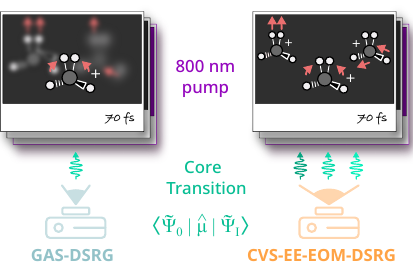}
\end{tocentry}

\begin{abstract}
We formulate and implement a core-valence separated equation-of-motion-driven similarity renormalization group (CVS-EE-EOM-DSRG) for X-ray transient absorption spectroscopy (XTAS).
This method uses a Hermitian transform-then-diagonalize framework based on the multireference DSRG (MR-DSRG) effective Hamiltonian to compute multiple core-excited states from a common correlated parent state.
The resulting method has a computational cost that scales as $\mathcal{O}(N^5)$ with respect to the system size $N$.
We develop three variants of the theory based on different truncations of the underlying MR-DSRG method: two perturbative variants (DSRG-MRPT2 and DSRG-MRPT3) and one nonperturbative variant in which the transformed Hamiltonian is truncated at the two-body level [MR-LDSRG(2)].
The accuracy of these variants is first benchmarked against near-exact heat-bath configuration interaction reference data generated with an efficient open-source implementation developed in this work for XAS simulations.
We further benchmark CVS-EE-EOM-DSRG against established single-reference and multireference methods by computing vertical core-excitation energies for a set of small molecules at equilibrium geometries and the potential energy curve of a core-excited state of \ce{N2}.
Comparisons with high-level theoretical results and experimental data show that the DSRG-MRPT3 and MR-LDSRG(2) versions provide accurate core-excitation energies.
To demonstrate the applicability of CVS-EE-EOM-DSRG to ultrafast dynamics, we revisit the symmetry-breaking Jahn--Teller dynamics following strong-field ionization of methane.
By computing the high-energy region of the XTAS spectrum, which has been challenging to describe theoretically, our results provide additional insight into intramolecular vibrational energy redistribution during the relaxation dynamics of \ce{CH4+}.
\end{abstract}
\maketitle
\pagebreak

\section{Introduction}
X-ray transient absorption spectroscopy (XTAS) provides an element-specific probe of ultrafast electronic and structural dynamics.\cite{bressler.2004.10.1021/cr0206667, geneaux.2019.10.1098/rsta.2017.0463, bhattacherjee.2018.10.1021/acs.accounts.8b00462, kraus.2018.10.1038/s41570-018-0008-8, ochmann.2017.10.1021/jacs.6b12992, pertot.2017.10.1126/science.aah6114, rott.2021.10.1063/4.0000102, scutelnic.2021.10.1038/s41467-021-25045-0, ridente.2023.10.1126/science.adg4421, zinchenko.2023.10.1063/4.0000217, ross.2024.10.1038/s42005-024-01794-4, tross.2024.10.1021/jacs.4c07523}
In an XTAS experiment, a pump pulse initiates the dynamics by preparing a nonequilibrium electronic wave packet, and a delayed X-ray pulse then interrogates the dynamics via transitions from occupied core to low-lying unoccupied orbitals.
Because core excitation energies and intensities are highly sensitive to the local chemical environment of the absorbing atom, XTAS can reveal changes in charge distribution, bonding, and molecular geometry.
Interpreting XTAS, however, remains challenging because it requires theoretical methods that can accurately describe core-excitation energies and intensities along nonequilibrium nuclear geometries that may display orbital near-degeneracies and pronounced multiconfigurational character.

Electronic structure methods designed to simulate the core-excited states relevant to X-ray absorption spectroscopy can be broadly divided into two classes: 1) methods that directly optimize selected electronic states, and 2) linear-response and equation-of-motion methods.
The first category includes state-specific methods\cite{bagus.1965.10.1103/PhysRev.139.A619,navesdebrito.1991.10.1063/1.460898,besley.2009.10.1063/1.3092928,triguero.1998.10.1103/PhysRevB.58.8097, verma.2016.10.1021/acs.jctc.5b00817, hait.2020.10.1021/acs.jpclett.9b03661, jana.2023.10.1021/acs.jctc.3c00202, norman.2018.10.1021/acs.chemrev.8b00156,arias-martinez.2022.10.1039/D2CP01998A} and multistate methods such as restricted and generalized active-space self-consistent-field (RASSCF and GASSCF) theory with or without perturbative corrections.\cite{jensen.1987.10.1063/1.453590, couto.2020.10.1039/D0CP02207A, lindblad.2020.10.1103/PhysRevLett.124.203001,ma.2011.10.1063/1.3611401, huang.2022.10.1021/acs.jctc.1c00884, huang.2023.10.1063/5.0137096} 
Multiconfigurational pair-density functional theory (MC-PDFT) has also been applied to simulate X-ray absorption spectra of transition-metal systems.\cite{ghosh.2023.10.1021/acs.jpclett.3c00611,khurana.2024.10.1021/acs.jpclett.4c02410,guo.2025.10.1063/5.0303651,guo.2026.10.1039/d6sc00669h}
Because these methods relax orbitals in the presence of a core hole, they capture the most important changes in the wavefunction and often yield highly accurate core-excitation energies.
However, optimizing and tracking many core-excited states can be challenging due to convergence issues and discontinuities caused by root flipping, especially when following nonequilibrium geometries encountered in XTAS simulations.
For state-specific approaches, evaluating transition properties is more complicated because the ground and core-excited states are described with different orbital bases.

Response-type methods, including Green's function approaches~\cite{schirmer.1982.10.1103/PhysRevA.26.2395, barth.1985.10.1088/0022-3700/18/5/008, wenzel.2014.10.1002/jcc.23703, wenzel.2015.10.1063/1.4921841} and equation-of-motion coupled-cluster (EOM-CC) methods,\cite{stanton.1993.10.1063/1.464746, krylov.2008.10.1146/annurev.physchem.59.032607.093602, bartlett.2012.10.1002/wcms.76, coriani.2015.10.1063/1.4935712, vidal.2019.10.1021/acs.jctc.9b00039, vidal.2020.10.1021/acs.jpclett.0c02027, thielen.2021.10.1063/5.0047134} provide an alternative strategy by computing multiple excited states from a common parent state.
However, standard response methods do not optimize a separate set of orbitals for each core-excited state, therefore reducing their accuracy.
In these methods, orbital relaxation is represented through a linear excitation operator, and its description can be incomplete in practical truncation schemes such as those employing singles and doubles.\cite{stanton.1993.10.1063/1.464746, schirmer.1982.10.1103/PhysRevA.26.2395, simons.2021.10.1063/5.0036631, simons.2023.10.1080/00268976.2022.2088421}
Nevertheless, the modeling of core-hole relaxation effects and shake-up states (characterized by multi-electron excitations) can be improved by including higher-rank excitations, at the expense of increased computational demands.\cite{park.2019.10.1063/1.5117841, matthews.2020.10.1080/00268976.2020.1771448, simons.2022.10.1021/acs.jctc.2c00268}

The ability of response-type methods to compute multiple excited states makes them especially attractive for XTAS simulations, where many core-excited states must be evaluated along nuclear trajectories.
However, most response methods start from a single-reference description of the ground state and may become unreliable at nonequilibrium geometries relevant to XTAS simulations.
These limitations have motivated the development of multireference response approaches, such as multireference algebraic diagrammatic construction (MR-ADC),\cite{sokolov.2018.10.1063/1.5055380} for describing core-excited spectra in more challenging systems.\cite{mazin.2023.10.1021/acs.jctc.3c00477}

In this work, we develop an electronic-excitation equation-of-motion (EE-EOM) framework based on the multireference driven similarity renormalization group (MR-DSRG)~\cite{evangelista.2014.10.1063/1.4890660, li.2019.10.1146/annurev-physchem-042018-052416} for computing X-ray absorption spectra of transient species.
Our EE-EOM formalism builds on the recently introduced EOM-DSRG for valence- and core-level ionization energies,\cite{zhao.2025.10.1021/acs.jctc.5c00992, li.2025.10.1021/acs.jctc.5c01616} 
which extends upon earlier developments in  Hermitian multireference response-type methods.\cite{sokolov.2018.10.1063/1.5055380,li.2025.10.1063/5.0261000} 
To target core-excited states, we combine the EE-EOM-DSRG framework with the core-valence separation (CVS) technique\cite{cederbaum.1980.10.1103/PhysRevA.22.206} and perturbative and non-perturbative treatments of dynamical correlation in the parent state.\cite{li.2015.10.1021/acs.jctc.5b00134, li.2017.10.1063/1.4979016, li.2016.10.1063/1.4947218}
Furthermore, we extend the original EOM-DSRG approach beyond singlet ground states via a spin-ensemble formalism.

We benchmark the resulting CVS-EE-EOM-DSRG methods against selected CI~\cite{huron.1973.10.1063/1.1679199, tubman.2016.10.1063/1.4955109, schriber.2016.10.1063/1.4948308, holmes.2016.10.1021/acs.jctc.6b00407, sharma.2017.10.1021/acs.jctc.6b01028} near-exact results obtained from a new implementation of heat-bath configuration interaction (HBCI)~\cite{holmes.2016.10.1021/acs.jctc.6b00407, sharma.2017.10.1021/acs.jctc.6b01028} for core-excited states.
Selected CI methods have previously been applied to a variety of core-level spectroscopies.
Reinholdt and co-workers recently developed a linear-response selected CI framework and applied it to the water K-edge X-ray absorption spectrum.\cite{reinholdt.2026.10.1021/acs.jctc.5c01676}
Selected CI calculations have also been reported for core-ionization energies and double-core-hole photoelectron spectra.\cite{marie.2026.10.1021/acs.jctc.6c00713, ferte.2020.10.1021/acs.jpclett.0c01167}

Finally, we demonstrate the applicability of the CVS-EE-EOM-DSRG to XTAS by revisiting symmetry-breaking Jahn--Teller (JT) relaxation following strong-field ionization of methane.\cite{ridente.2023.10.1126/science.adg4421}
By accessing higher-energy core-excited states that were previously difficult to study theoretically, we identify additional spectral regions that report on intramolecular vibrational energy redistribution in the relaxation dynamics of \ce{CH4+}.

\section{Theory}
\subsection{The EOM-DSRG formalism}
\label{subsec:eomdsrg}

In this section, we briefly review the EOM-DSRG formalism.\cite{zhao.2025.10.1021/acs.jctc.5c00992, li.2025.10.1021/acs.jctc.5c01616}
We begin from the MR-DSRG representation of the ground state ($\Psi_0$), $\ket{\Psi_0} = e^{\hat{A}}\ket{\Phi_0}$, where $\Phi_0$ is a multideterminantal reference state $\ket{\Phi_0} = \sum_{\mu=1}^{d} c_\mu \ket{\phi_\mu}$ built from a set of Slater determinants $\mathcal{M} = \{ \phi_\mu \}$.
The operator $\hat{A} = \hat{T} - \hat{T}^{\dagger}$ is the anti-Hermitian combination of the cluster operator $\hat{T}$, and $\hat{T}$ is parameterized as in the internally contracted generalization of coupled-cluster theory.\cite{evangelista.2011.10.1063/1.3559149, hanauer.2011.10.1063/1.3592786}
The goal of the MR-DSRG is to perform a unitary transformation of the Hamiltonian ($\hat{H}$) that progressively suppresses the couplings between the reference state $\Phi_0$ and  (internally-contracted) excited configurations.
The resulting transformed Hamiltonian is then $\bar{H}(s) = e^{-\hat{A}(s)} \hat{H} e^{\hat{A}(s)}$, and we denote its non-diagonal elements that we seek to remove as $\bar{H}^{\mathrm{N}}(s)$.
The MR-DSRG method achieves only a partial elimination of the non-diagonal part of $\bar{H}$ to avoid numerical divergences caused by intruder states, solving a set of equations of the form $[\bar{H}(s)]^{\mathrm{N}} = \hat{R}(s)$, where $\hat{R}(s)$ is a regularization term derived by a second-order perturbative analysis of the similarity renormalization group.\cite{evangelista.2014.10.1063/1.4890660, li.2019.10.1146/annurev-physchem-042018-052416}
In these equations, the flow parameter $s$ controls the suppression of the off-diagonal couplings of $\bar{H}(s)$ according to their associated energy scales, a characteristic feature of renormalization group transformations.
As a consequence, the ground-state MR-DSRG energy and excitation energies from its EOM extension depend on $s$.
To simplify notation, we drop the ``$(s)$'' from all $s$-dependent quantities in the following discussion.
Further details about the ground-state DSRG approach and its truncation schemes can be found in Refs.~\citenum{li.2015.10.1021/acs.jctc.5b00134, li.2017.10.1063/1.4979016, li.2016.10.1063/1.4947218,li.2019.10.1146/annurev-physchem-042018-052416}.

The EOM-DSRG formalism follows standard EOM theory and expresses the $\alpha$-th excited state ($\Psi_{\alpha}$) via the action of a state-transfer operator ($\bar{\mathcal{R}}$) from the MR-DSRG approximate ground state $\Psi_0$:
\begin{equation}
\ket{\Psi_{\alpha}}=\bar{\mathcal{R}}_{\alpha}\ket{\Psi_0}
\end{equation}
We obtain excited-state energies by variational minimization of the average energy of $N$ excited states subject to orthonormality constraints via the Lagrangian:
\begin{equation}
\label{eq:eom-variational}
\begin{split}
\mathcal{L}[\{\bar{\mathcal{R}}_{\alpha}\}]
=& \, \sum_\alpha^{N} \braket{\Psi_0|\bar{\mathcal{R}}_{\alpha}\adj\hat{H}\bar{\mathcal{R}}_{\alpha}|\Psi_0} \\
&- \sum_{\alpha\beta}^{N} \lambda_{\alpha\beta} (\braket{\Psi_0|\bar{\mathcal{R}}\adj_{\beta}\bar{\mathcal{R}}_{\alpha}|\Psi_0} - \delta_{\alpha \beta})
\end{split}
\end{equation}
By representing $\bar{\mathcal{R}}_{\alpha}$ in the self-consistent excitation operator form\cite{prasad.1985.10.1103/PhysRevA.31.1287, datta.1993.10.1103/PhysRevA.47.3632} as $\bar{\mathcal{R}}_{\alpha} \equiv e^{\hat{A}}\hat{\mathcal{R}}_{\alpha}e^{-\hat{A}}$ where $\mathcal{R}_{\alpha}$ is a linear excitation operator, we may express the EOM functional using the similarity-transformed Hamiltonian.
The operator $\hat{\mathcal{R}}_{\alpha}$ is expanded in a set of excitation operators $\{\hat{\rho}_p\}$ with amplitudes $r_{\alpha}^p$:
\begin{equation}
\label{eq:r operator}
	\hat{\mathcal{R}}_{\alpha} = \sum_{p = 1}^{n_{\mathrm{eom}}}r_{\alpha}^{p}\hat{\rho}_p
\end{equation}
Imposing stationarity of $\mathcal{L}$ with respect to  changes in the (real) amplitudes $r_{\alpha}^p$ and the Lagrange multipliers $\lambda_{\alpha\beta}$ leads to the following Hermitian generalized eigenvalue problem:
\begin{equation}
\bar{\mathbf{H}}\mathbf{r}_{\alpha} = E_{\alpha}\mathbf{Sr}_{\alpha}
\label{eq:eom_tht}
\end{equation}
where $E_{\alpha}$ is the energy of the $\alpha$-th excited state, while the EOM effective Hamiltonian ($\mathbf{\bar{H}}$) and the metric matrix ($\mathbf{S}$ ) are defined as:
\begin{equation}
\mathbf{\bar{H}}_{pq} = \braket{\Phi_0|\hat{\rho}_p^{\dagger}\bar{H}\hat{\rho}_q|\Phi_0}, \quad 
\mathbf{S}_{pq} = \braket{\Phi_0|\hat{\rho}_p^{\dagger}\hat{\rho}_q|\Phi_0}
\end{equation}
While orthogonality among the excited states is guaranteed by the Lagrangian constraints, orthogonality between the ground and $\alpha$-th excited states must be enforced via the following constraint, known as the weak form of the killer condition:\cite{li.2025.10.1063/5.0261000}
\begin{equation}
\label{eq:weak-killer}
\braket{\Psi_0|\Psi_\alpha} = \braket{\Phi_0|\hat{\mathcal{R}}_{\alpha}|\Phi_0} = 0
\end{equation}
This condition may be enforced by choosing a basis of excitation operators that satisfy the condition $\braket{\Phi_0|\hat{\rho}_p|\Phi_0} = 0$.

The EOM-DSRG formalism is agnostic to the particular choice of the underlying MR-DSRG method.
We investigate three approximations to the transformed Hamiltonian: second- and third-order perturbation theory (EOM-DSRG-PT2, EOM-DSRG-PT3) and  a non-perturbative approximation that truncates $\bar{H}$ to one- and two-body operators [EOM-LDSRG(2)].
These schemes are based on the DSRG-MRPT2,\cite{li.2015.10.1021/acs.jctc.5b00134} DSRG-MRPT3,\cite{li.2017.10.1063/1.4979016} and MR-LDSRG(2) methods,\cite{li.2016.10.1063/1.4947218} respectively.

For an open-shell parent state with spin $S$, we treat all $2S+1$ multiplet components $\{\ket{\Phi_{0}^{S M_S}}\}$ on an equal footing by defining an ensemble density operator:\cite{li.2021.10.1063/5.0059362}
\begin{equation}
\hat{D}_0 = \frac{1}{2S+1} \sum_{M_S=-S}^{S}\ket{\Phi_{0}^{S M_S}}\bra{\Phi_{0}^{S M_S}}
\end{equation}
where the reference states are built from common spatial orbitals.
We average the reduced density matrices over these components, then use the resulting ensemble-averaged density matrices to construct the density cumulants and define generalized normal ordering for the parent state DSRG computations.
For example, a doublet reference is represented by an equal mixture of its $M_S=+1/2$ and $M_S=-1/2$ components.

To extend the EOM equations to a spin multiplet, we generalize the energy functional in \cref{eq:eom-variational} to an ensemble trace, which reads when expressed in terms of $\bar{H}$ as:
\begin{equation}
\begin{split}
\mathcal{L}_{\mathrm{ens}} ={}& \sum_{\alpha}^{N} \operatorname{Tr}\left(\hat{D}_0 \hat{\mathcal{R}}_\alpha^\dagger \bar{H} \hat{\mathcal{R}}_\alpha \right) \\
&- \sum_{\alpha\beta}^{N}\lambda_{\alpha\beta} \left[ \operatorname{Tr}\left(\hat{D}_0 \hat{\mathcal{R}}_\beta^\dagger \hat{\mathcal{R}}_\alpha \right) -\delta_{\alpha\beta}\right]
\end{split}
\label{eq:ensemble-lagrangian}
\end{equation}
Imposing stationarity with respect to $r_\alpha^p$ and $\lambda_{\alpha\beta}$, followed by diagonalization of the multiplier matrix, gives a generalized eigenvalue problem for the ensemble parent state:
\begin{equation}
\mathbf{\bar{H}}^{\mathrm{ens}}\mathbf{r}_\alpha = E_\alpha\mathbf{S}^{\mathrm{ens}}\mathbf{r}_\alpha
\label{eq:ensemble-eom}
\end{equation}
and the EOM effective Hamiltonian and metric matrices are ensemble traces:
\begin{equation}
\begin{split}
\bar{H}^{\mathrm{ens}}_{pq} &= \operatorname{Tr}\left(\hat{D}_0\hat{\rho}_p^\dagger\bar{H}\hat{\rho}_q\right)\\
S^{\mathrm{ens}}_{pq} &= \operatorname{Tr}
\left(\hat{D}_0\hat{\rho}_p^\dagger\hat{\rho}_q\right)
\end{split}
\end{equation}
In the ensemble formulation, the weak form of the killer condition, which guarantees orthogonality between the parent and the excited states, becomes a set of constraints for all pairs of reference states in the ensemble:
\begin{equation}
\label{eq:ens-parent-orthogonality}
\braket{\Phi_0^{S M_S}|\hat{\mathcal{R}}_\alpha|\Phi_0^{S M'_S}}=0 \qquad\forall M_S,M'_S
\end{equation}
We discuss the way we enforce \cref{eq:ens-parent-orthogonality} in the next section.

\subsection{Electron-Excitation EOM-DSRG}
\label{subsec:ee-eom}

In this section, we describe how we parameterize $\hat{\mathcal{R}}_{\alpha}$ to model electronic excitations in EE-EOM-DSRG.
The excitation operator $\hat{\mathcal{R}}$ (we omit the state index $\alpha$ for clarity) is split into an internal and an external part, $\hat{\mathcal{R}} = \hat{\mathcal{R}}^{\mathrm{int}} + \hat{\mathcal{R}}^{\mathrm{ext}}$.
We parameterize the external part $\hat{\mathcal{R}}^{\mathrm{ext}}$ using the same form as in EOM-ic-MRUCC,\cite{li.2025.10.1063/5.0261000}
while, in the internal part $\hat{\mathcal{R}}^{\mathrm{int}}$, we replace the previously employed projected form~\cite{li.2025.10.1063/5.0261000} with many-body internal operators.
Consequently, $\hat{\mathcal{R}}^{\mathrm{int}}$ does not satisfy the conventional killer condition $(\hat{\mathcal{R}}^{\mathrm{int}})^\dagger \ket{\Phi_0} = 0$.
However, imposing the killer condition is unnecessary to formulate the EOM-DSRG working equations, as it is only relevant for expressing the equations in double-commutator form.
A more detailed discussion of this point is provided in ref~\citenum{zhao.2025.10.1021/acs.jctc.5c00992}.
With these choices, and truncating $\hat{\mathcal{R}}$ at the two-hole--two-particle (2h2p) level, the EE-EOM-DSRG excitation operator is:
\begin{equation}
	\hat{\mathcal{R}} = \sum_{i}^{\mathbf{H}}{}\sum_{a}^{\mathbf{P}}{}r^i_a\{\hat{a}_i^a\}+\frac{1}{4}\sum_{ij}^{\mathbf{H}}{}\sum_{ab}^{\mathbf{P}}{}r^{ij}_{ab}\{\hat{a}^{ab}_{ij}\}
\end{equation}
where the hole ($\textbf{H}$) and particle ($\textbf{P}$) composite spaces are $\textbf{H} = \textbf{C} \cup \textbf{A}$ and  $\textbf{P} = \textbf{A} \cup \textbf{V}$, defined from the core ($\textbf{C}$),  active ($\textbf{A}$), and virtual ($\textbf{V}$) orbital spaces, and the curly braces indicate generalized normal ordering.\cite{mukherjee.1997.10.1016/S0009-26149700714-8, kutzelnigg.1997.10.1063/1.474405, kong.2010.10.1063/1.3439395}

We exclude the scalar term from the excitation operator $\hat{\mathcal{R}}$ so that the weak killer condition is satisfied (\cref{eq:weak-killer}).
In traditional EOM-CC theory, the operator $\hat{\mathcal{R}}$ includes a scalar term $r_0$, which is nonzero for the $\alpha$-th state if it shares the same symmetry as the ground state, and zero otherwise.
Since the cluster amplitudes in EOM-CC obey the following projective condition:
\begin{equation}
\label{eq:projective}
	\braket{\Phi_0|\hat{\rho}_p^{\dagger}\bar{H}|\Phi_0} = 0
\end{equation}
the ground-state coupled-cluster solution corresponds to a root of  $\bar{H}$ for which $\hat{\mathcal{R}} = r_0 = 1$.
In EOM-UCC-related theories that are based on a projective approach,\cite{li.2025.10.1063/5.0261000} the scalar term becomes unnecessary: $r_0$ is always zero for excited states and equals one only for the ground-state solution.
However, although the MR-DSRG formalism also employs a unitary transformation, in its truncated form it does not satisfy the projective condition (\cref{eq:projective}), and the reference state is coupled to excited configurations.
As a result, including the scalar term leads to a ground-state root that differs from the MR-DSRG energy and, more importantly, violates size consistency.
From the perspective of the ensemble formulation, we note that for the EE-EOM-DSRG variant introduced above, omitting the scalar term from an ensemble normal-ordered excitation operator only guarantees $\operatorname{Tr}(\hat{D}_0\hat{\mathcal{R}}_\alpha)=0$, which does not imply that each overlap in \cref{eq:ens-parent-orthogonality} vanishes.
Additional constraints on the excitation operators may therefore be needed for a general ensemble.
However, as detailed below, in the CVS formulation introduced in \cref{subsec:cvsee}, \cref{eq:ens-parent-orthogonality} is satisfied automatically.

\subsection{EE-EOM-DSRG with core-valence separation for X-ray absorption spectroscopy}
\label{subsec:cvsee}

\begin{figure*}[!htb]
\centering
\includegraphics[width=6.25in]{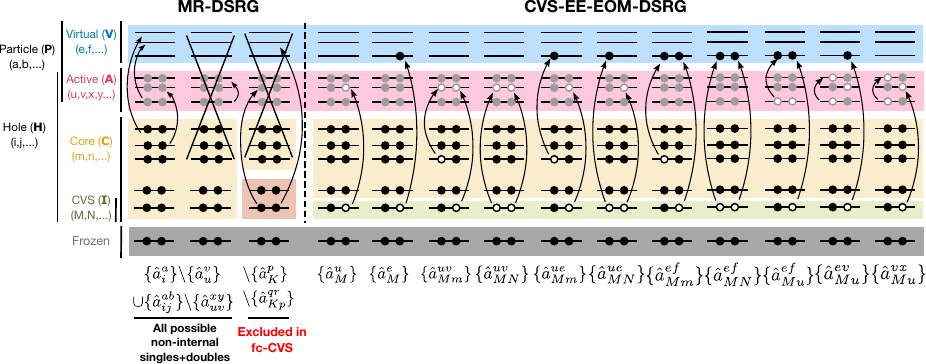} 

\caption{\label{fig:cvs}
Orbital spaces and schematic definitions of the cluster operator ($\hat{T}$, left) and the EOM excitation operator ($\hat{\mathcal{R}}$, right) used in the MR-DSRG and CVS-EE-EOM-DSRG schemes. Curved arrows represent electron excitations. Crossed-out terms are excluded from the definition of an operator. Core orbitals probed in the excitation process are shown in green.
}
\end{figure*}

In this work, we focus on core excitations probed experimentally by X-ray absorption spectroscopy.
However, some modifications to the theory are necessary for application in the X-ray regime since core-excited states are embedded in a sea of valence excitations and are difficult to access with standard iterative diagonalization algorithms.
To address this challenge, we employ the core-valence separation (CVS) approximation, which enables efficient computation of core-excited states by neglecting couplings between configurations with a hole in the selected core orbitals and those without such a hole.
The CVS strategy was first proposed by Cederbaum et al.\cite{cederbaum.1980.10.1103/PhysRevA.22.206} and has since been widely used to simulate core-level excitations and ionizations by restricting the configuration space.\cite{coriani.2015.10.1063/1.4935712, vidal.2019.10.1021/acs.jctc.9b00039, schirmer.2001.10.1063/1.1418437, thiel.2003.10.1063/1.1584658, wenzel.2014.10.1002/jcc.23703, wenzel.2015.10.1063/1.4921841, demoura.2022.10.1039/D1CP05476G, li.2025.10.1021/acs.jctc.5c01616, garner.2020.10.1063/5.0020595, peng.2019.10.1021/acs.jpca.8b12259}
Some of the present authors recently incorporated the CVS approximation into the IP-EOM-DSRG framework to enable the simulation of core-ionized states.\cite{li.2025.10.1021/acs.jctc.5c01616}
That work examined two CVS schemes that differ in how they treat core orbitals during the ground-state MR-DSRG step.
Both schemes define a set of CVS orbitals that is used to restrict the EOM excitation operator.
In the full-CVS scheme, the ground-state MR-DSRG correlation treatment includes electrons occupying the CVS orbitals. 
In contrast, in the frozen-core CVS (fc-CVS) scheme,\cite{vidal.2019.10.1021/acs.jctc.9b00039} the CVS orbitals are kept doubly occupied during the ground-state MR-DSRG computation.
\Cref{fig:cvs} illustrates the orbital spaces and schematic definitions of the cluster and EOM excitation operators used in the MR-DSRG and CVS-EE-EOM-DSRG schemes.
Both the ground- and excited-state calculations exclude excitations from a separate frozen orbital space.
Moreover, every excitation retained in $\mathcal{R}$ creates a hole in the CVS orbitals, which are doubly occupied in all reference configurations.
Since all reference configurations have doubly occupied CVS orbitals, the resulting core-excited configurations are orthogonal to every reference state; therefore, this parameterization satisfies the ensemble killer condition (\cref{eq:ens-parent-orthogonality}).
In this work, we assess these two CVS schemes by comparing their predicted core-excitation energies with reference values approaching full configuration interaction (FCI) quality.

The computational cost of CVS-EE-EOM-DSRG is determined by the underlying MR-DSRG ground-state method and the subsequent CVS-EE-EOM calculation.
We use the notation $N_{\mathbf{X}}$ to denote the size of orbital space $\mathbf{X}$. 
In the situation where $N_{\mathbf{V}} > N_{\mathbf{C}} \gg N_{\mathbf{A}}$, DSRG-MRPT2 scales as $\mathcal{O}(N_{\mathbf{C}}^2N_{\mathbf{V}}^2)$ (ignoring the cost of transforming the two-electron integrals), and DSRG-MRPT3 and MR-LDSRG(2) scale as $\mathcal{O}(N_{\mathbf{C}}^2N_{\mathbf{V}}^4)$, with the latter requiring an iterative procedure.
The CVS-EE-EOM step scales as $\mathcal{O}(N_{\mathbf{I}}N_{\mathbf{C}}N_{\mathbf{V}}^4)$, arising from the cost of contracting the $\mathbf{VVVV}$ block of $\bar{H}$ with the $r^{\mathbf{IC}}_{\mathbf{VV}}$ amplitudes.
Additionally, the cost associated with the active space scales as $\mathcal{O}(N_{\mathbf{I}}N_{\mathbf{A}}^{10})$, arising from the contraction between the $\mathbf{AAAA}$ block of $\bar{H}$ and the $r^{\mathbf{IA}}_{\mathbf{AA}}$ amplitudes.
A direct evaluation of the matrix elements needed in the CVS-EE-EOM step with $\mathcal{R}$ truncated to doubles would in principle require up to the 5-body reduced density cumulants.
As in the previous IP-EOM-DSRG work,\cite{zhao.2025.10.1021/acs.jctc.5c00992} we avoid this step by using Dyall's commutator trick:\cite{dyall.1995.10.1063/1.469539}
\begin{equation}
	\label{eq:commutator_trick}
	\braket{\Phi_0|\hat{\rho}_p^{\dagger}\bar{H}\hat{\rho}_q|\Phi_0} = \braket{\Phi_0|\hat{\rho}_p^{\dagger}[\bar{H},\hat{\rho}_q]|\Phi_0}+\braket{\Phi_0|\hat{\rho}_p^{\dagger}\hat{\rho}_q\bar{H}|\Phi_0},
\end{equation}
so that only up to 4-body reduced density cumulants are required.
This simplification applies to relaxed reference states that diagonalize $\bar{H}$ in the model space.

Last, we discuss the scaling property of CVS-EE-EOM-DSRG.
As discussed in our previous work,\cite{zhao.2025.10.1021/acs.jctc.5c00992, li.2025.10.1021/acs.jctc.5c01616} the EOM-DSRG formalism does not yield fully size-intensive excitation energies.
Size intensivity refers to the property that excitation energies remain invariant in the presence of non-interacting subsystems.
As demonstrated in Appendix B of Ref.~\citenum{li.2025.10.1063/5.0261000}, a necessary condition for achieving size intensivity is that the cluster amplitudes satisfy the projective condition (\cref{eq:projective}).
This condition is not fulfilled by the MR-DSRG formalism in its present form.
However, full size intensivity errors are small for realistic systems when simulating ionization processes.\cite{zhao.2025.10.1021/acs.jctc.5c00992, li.2025.10.1021/acs.jctc.5c01616}
The excitation energies obtained from CVS-EE-EOM-DSRG can be made rigorously core-intensive by employing a hybrid flow parameter scheme, in which the flow parameter for the core-virtual one-body components of the effective Hamiltonian ($\bar{H}_e^m$, $\forall m \in \mathbf{C}$ and $e\in\mathbf{V}$) is set to infinity, while a finite value of $s$ is used for all other components.
A complete proof of this point for CVS-IP-EOM-DSRG is provided in Ref.~\citenum{li.2025.10.1021/acs.jctc.5c01616}.
Our numerical tests show that this modification introduces only a negligible deviation (on the order of $10^{-5} E_{\mathrm{h}}$ or less) in the ground-state energy.\cite{li.2025.10.1021/acs.jctc.5c01616}
We adopt this hybrid flow parameter scheme for all calculations reported in this work.
For brevity, we will remove the `CVS-EE' prefix in the abbreviations of CVS-EE-EOM-DSRG theories henceforth.

We test core intensivity numerically by computing the vertical core-excitation energies of \ce{HF} at both the equilibrium geometry ($r_e$) and a stretched geometry ($2r_e$) in the presence of an increasing number of noninteracting helium atoms.
All calculations are carried out with EOM-DSRG-PT3 using the cc-pCVTZ-DK basis and a scalar X2C treatment.\cite{dyall.2001.10.1063/1.1413512, liu.2009.10.1063/1.3159445}
In all cases, the core-intensivity error is negligible, remaining on the order of $10^{-10}$ eV or smaller, which confirms that the EOM-DSRG formalism is core intensive.
We also examine the full-intensivity error by computing vertical core-excitation energies of the \ce{HF} + \ce{HF} composite system.
The full-intensivity error of EOM-DSRG-PT3 is 16.4 meV at the equilibrium geometry and 8.9 meV at the stretched geometry, both at least one order of magnitude smaller than the intrinsic error of the method, as will be shown in \Cref{sec:results}.

\subsection{Evaluation of oscillator strengths}
In this study, we also extend our approach to evaluate the transition oscillator strength between ground and core-excited states.
For the $\alpha$-th electronic transition, the isotropically averaged oscillator strength within the electric-dipole approximation can be expressed in atomic units as:
\begin{equation}
	f_{\alpha} = \frac{2}{3}\omega_{\alpha}|\boldsymbol{\mu}_{\alpha \leftarrow 0}|^2
\end{equation}
where $\omega_{\alpha}$ is the excitation energy defined as $E_{\alpha} - E_0$, and $\boldsymbol{\mu}_{\alpha \leftarrow 0}$ is the transition dipole moment between the ground ($\Psi_0$) and core-excited state ($\Psi_{\alpha}$).

The transition dipole moment can be evaluated efficiently within the MR-DSRG framework:\cite{li.2018.10.1063/1.5019793}
\begin{equation}
\label{eq:transdip}
\begin{split}
	\boldsymbol{\mu}_{\alpha \leftarrow 0} &= \langle\Psi_{\alpha}|\hat{\boldsymbol{\mu}}|\Psi_0\rangle \\
	&= \langle\Phi_0|\hat{\mathcal{R}}_{\alpha}^{\dagger}e^{-\hat{A}(s)}\hat{\boldsymbol{\mu}}e^{\hat{A}(s)}|\Phi_0\rangle
\end{split}
\end{equation}
Here $\hat{\boldsymbol{\mu}}$ is the dipole operator, which can be written in a normal-ordered form as:
\begin{equation}
	\hat{\boldsymbol{\mu}} = \boldsymbol{\mu}_0 + \sum_{pq}^{\textbf{G}}\boldsymbol{\mu}^q_p\{\hat{a}^p_q\}
\end{equation}
where $\boldsymbol{\mu}^q_p = -\langle\varphi_p|\mathbf{r}|\varphi_q\rangle$ are dipole integrals in the molecular orbital basis and the vector $\boldsymbol{\mu}_0 = \sum\limits_{ij}^{\textbf{H}}\boldsymbol{\mu}^j_i\gamma^{i}_j$ is the expectation value of the dipole operator with respect to the reference state or density matrix.
X2C picture-change corrections to the dipole operator are neglected.

An order-by-order expansion of the transformed dipole operator, $\bar{\boldsymbol{\mu}} = e^{-\hat{A}(s)} \hat{\boldsymbol{\mu}} e^{\hat{A}(s)}$, can be derived consistently with that of the effective Hamiltonian, including the ensemble-averaged form.
In this work, however, we adopt a nonperturbative scheme truncated at the two-body level, as in the MR-LDSRG(2) method.
Across all levels of the EOM-DSRG theory, we approximate $\bar{\boldsymbol{\mu}}$ using a series expansion where each commutator is truncated as follows (with the retained many-body rank indicated as subscripts):
\begin{equation}
	\bar{\boldsymbol{\mu}}_{0,1,2} = \hat{\boldsymbol{\mu}} + 
	[\hat{\boldsymbol{\mu}},\hat{A}(s)]_{0,1,2}
	+ \frac{1}{2!} 	[[\hat{\boldsymbol{\mu}},\hat{A}(s)]_{1,2},\hat{A}(s)]_{0,1,2} + \ldots
\end{equation}

\section{Implementation}
All EOM-DSRG calculations are performed using \textsc{NiuPy},\cite{Li_niupy_Open-source_implementation_2025} with the CASSCF and MR-DSRG ground-state calculations carried out using a development version of \textsc{Forte}.\cite{evangelista.2024.10.1063/5.0216512}
Working equations and executable tensor-contraction code are generated at runtime with a development version of \textsc{Wick\&d}.\cite{evangelista.2022.10.1063/5.0097858}
To solve the EOM-DSRG equations, we transform the generalized eigenvalue problem in \cref{eq:eom_tht} into the standard form $\mathbf{\tilde{H}\tilde{r} = E\tilde{r}}$, where $\mathbf{\tilde{H}} = \mathbf{S}^{-1/2}\mathbf{\bar{H}}\mathbf{S}^{-1/2}$ and $\mathbf{\tilde{r}} = \mathbf{S}^{1/2}\mathbf{r}$.
The inverse square root $\mathbf{S}^{-1/2}$ is evaluated efficiently by exploiting the block-diagonal structure of $\mathbf{S}$.
Linear dependencies are removed using a threshold of $\eta_{\mathrm{d}} = 10^{-10}$, except for spectator excitations ($\hat{a}_M^u$ and $\hat{a}_{Mu}^{vx}$), where a looser threshold of $\eta_{\mathrm{s}} = 10^{-5}$ is employed.\cite{zhao.2025.10.1021/acs.jctc.5c00992, li.2025.10.1021/acs.jctc.5c01616}

We implement the HBCI method\cite{holmes.2016.10.1021/acs.jctc.6b00407,sharma.2017.10.1021/acs.jctc.6b01028} in the open-source software package \textsc{Forte2}~\cite{forte2} as a high-level reference approach for XAS simulations as detailed in \cref{app:hbci}.
Our HBCI implementation enables simulation of core-level spectroscopies by restricting calculations to exclude annihilation and/or creation of electrons in arbitrary orbital sets.
To efficiently select new important determinants without generating candidates that violate the CVS restrictions, we use a combination of integral pruning and bitwise masking to skip generating forbidden excitations.
The corresponding selected CI energies then converge to FCI with CVS restrictions in the limit of zero selection threshold.
For a system with only one CVS orbital, this restricts the CI space to determinants with zero or one electron in the CVS space.
We note that a similar scheme has been reported in the Stochastic GAS (S-GAS) framework by Al\'ias-Rodr\'iguez and coworkers.\cite{alias-rodriguez.2026.10.1021/acs.jctc.6c00965}
A key advantage of deterministic selected CI is that it computes transition density matrices efficiently from the CI coefficients, avoiding the stochastic sampling challenges of FCIQMC-based approaches.

\section{Results}
\label{sec:results}
\subsection{HBCI benchmarks and method calibration}
\label{sec:hbci}

\begin{figure*}[t]
\centering
\includegraphics[width=5in]{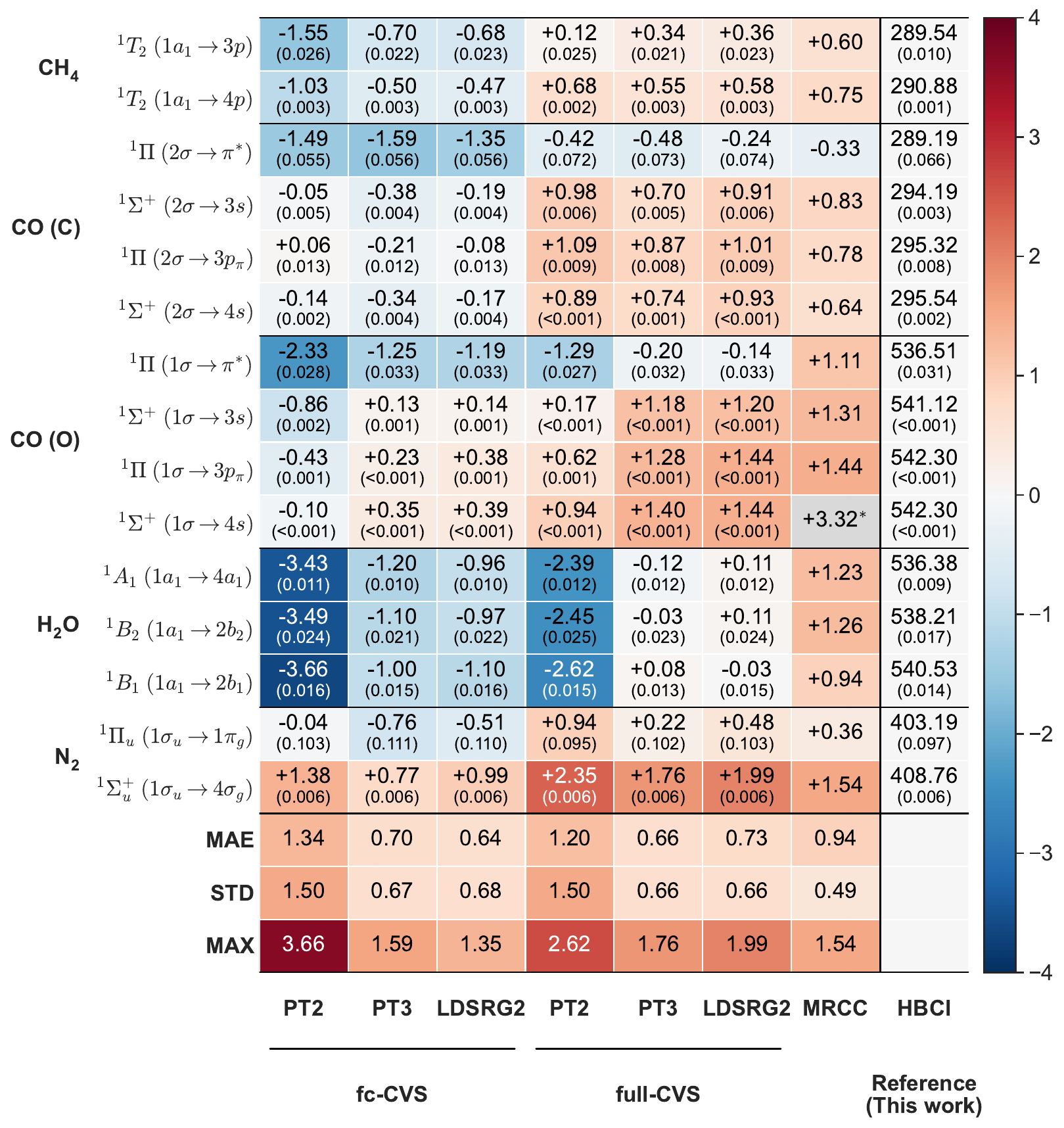} 
\caption{K-edge excitation energy errors (in eV, w.r.t. HBCI) for EOM-DSRG methods [PT2 = DSRG-MRPT2, PT3 = DSRG-MRPT3, LDSRG(2) = MR-LDSRG(2)] computed using the full-CVS and fc-CVS schemes using $s = 0.5~E_{\mathrm{h}}^{-2}$ and the aug-cc-pCVDZ basis set. Oscillator strengths $f$ are shown in parentheses below the EOM-DSRG and HBCI energy entries. Colors and statistics refer only to excitation-energy errors. IH-FSMRCC (MRCC) results and orbital assignments are taken from Ref.~\citenum{dutta.2014.10.1021/ct500285e}. $^{\ast}$The gray MRCC entry for the CO O K-edge $1\sigma\rightarrow4s$ transition is excluded from the MAE, STD, and MAX statistics as an outlier.}
\label{fig:dz_error}
\end{figure*}

In this section, we assess how the ground-state MR-DSRG approximation, the CVS scheme, and the flow parameter affect the performance of EOM-DSRG.
To this end, we compare absolute K-edge excitation energies, peak separations, and oscillator strengths for the \ce{CH4}, \ce{CO}, \ce{H2O}, and \ce{N2} molecules at their equilibrium geometries\cite{dutta.2014.10.1021/ct500285e} using HBCI results as reference values.
We also compare with results from the intermediate-Hamiltonian Fock-space multireference coupled-cluster (IH-FSMRCC) method.
All calculations employ the aug-cc-pCVDZ basis set~\cite{woon.1995.10.1063/1.470645, kendall.1992.10.1063/1.462569} and neglect relativistic effects, in accordance with the IH-FSMRCC study.\cite{dutta.2014.10.1021/ct500285e}
HBCI computations use restricted Hartree--Fock orbitals and correlate all electrons and orbitals, except for core-excited states, where we apply the CVS restriction to the determinant space.
For these equilibrium-geometry benchmarks, the reference excitation energies and peak separations are obtained from linearly extrapolated HBCI energies (energy vs. perturbative correction),\cite{holmes.2017.10.1063/1.4998614, burton.2024.10.1063/5.0192458} while the oscillator strengths are taken from single-point calculations with threshold $\epsilon_1 = 10^{-4}$.
We estimate the errors associated with the finite variational threshold by comparing the PT2-corrected HBCI excitation energies at $\epsilon_1 = 10^{-4}~E_{\mathrm{h}}$ with the extrapolated values. 
Extrapolation lowers the excitation energies by 0.003--0.256 eV, and the individual corrections are provided in the Supporting Information.
Reference HBCI excitation energies and oscillator strengths, together with the EOM-DSRG benchmark energies, peak separations, and flow-parameter data are also provided in the Supporting Information.
For the EOM-DSRG results, the initial active orbitals used in the CASSCF procedure are selected using the atomic valence active space (AVAS) method,\cite{sayfutyarova.2017.10.1021/acs.jctc.7b00128} with the resulting active spaces documented in the Supporting Information.
Unless otherwise specified, all EOM-DSRG calculations use a flow parameter of $s = 0.5~E_{\mathrm{h}}^{-2}$ and the core-intensive modification of the MR-DSRG formalism, following the recommendation of our previous CVS-IP-EOM-DSRG benchmark study.\cite{li.2025.10.1021/acs.jctc.5c01616}

The errors in the computed core-excitation energies are summarized in \cref{fig:dz_error}.
A comparison between the two CVS schemes shows that the fc-CVS variant generally underestimates the core-excitation energies relative to both the HBCI reference values and the corresponding full-CVS results.
Across most states and all three MR-DSRG approximations, the fc-CVS excitation energies are lower than the full-CVS values by approximately 1.0 eV.
This nearly uniform downward shift is consistent in both sign and magnitude with previous CVS-EOM-CCSD benchmarks,\cite{vidal.2019.10.1021/acs.jctc.9b00039} and reflects the imbalanced treatment of electron correlation from keeping the CVS orbitals doubly occupied in the ground-state MR-DSRG calculation.
By correlating all electrons in the ground-state step while restricting only the EOM excitation operator to the CVS space, the full-CVS scheme yields smaller MAEs at the PT2 and PT3 levels.
At the LDSRG(2) level, however, fc-CVS gives a smaller MAE of 0.64 eV, compared with 0.73 eV for full-CVS.

Earlier studies have identified cases where the fc-CVS approach appears more accurate due to favorable error cancellation.
For example, in CVS-EOM-CCSD, the fc-CVS scheme was found to reduce the absolute energy shift relative to experiment compared to the full-CVS scheme.\cite{vidal.2019.10.1021/acs.jctc.9b00039}
Similarly, in our earlier CVS-IP-EOM-DSRG benchmark,\cite{li.2025.10.1021/acs.jctc.5c01616} fc-CVS systematically lowered the computed core-ionization energies and improved agreement with high-level theoretical reference values.
However, this improvement arises from the cancellation of the negative CVS shift against other errors, including the effect of triple and higher excitations.\cite{carbone.2019.10.1016/bs.aiq.2019.05.005, park.2019.10.1063/1.5117841}

For this benchmark set, the full-CVS EOM-DSRG-PT3 and EOM-LDSRG(2) give MAEs of 0.66 and 0.73 eV, respectively, which are smaller than the MAE from IH-FSMRCC (0.94 eV) and from the full-CVS EOM-DSRG-PT2 (1.20 eV).
Their STDs are both 0.66 eV, smaller than the PT2 value of 1.50 eV but larger than the IH-FSMRCC value of 0.49 eV.
The IH-FSMRCC result for the CO O K-edge $1\sigma\rightarrow4s$ transition is excluded as an outlier from the error statistics.
Overall, full-CVS PT3 and LDSRG(2) provide accurate and consistent absolute excitation energies.

\begin{figure*}[t]
\centering
\includegraphics[width=4in]{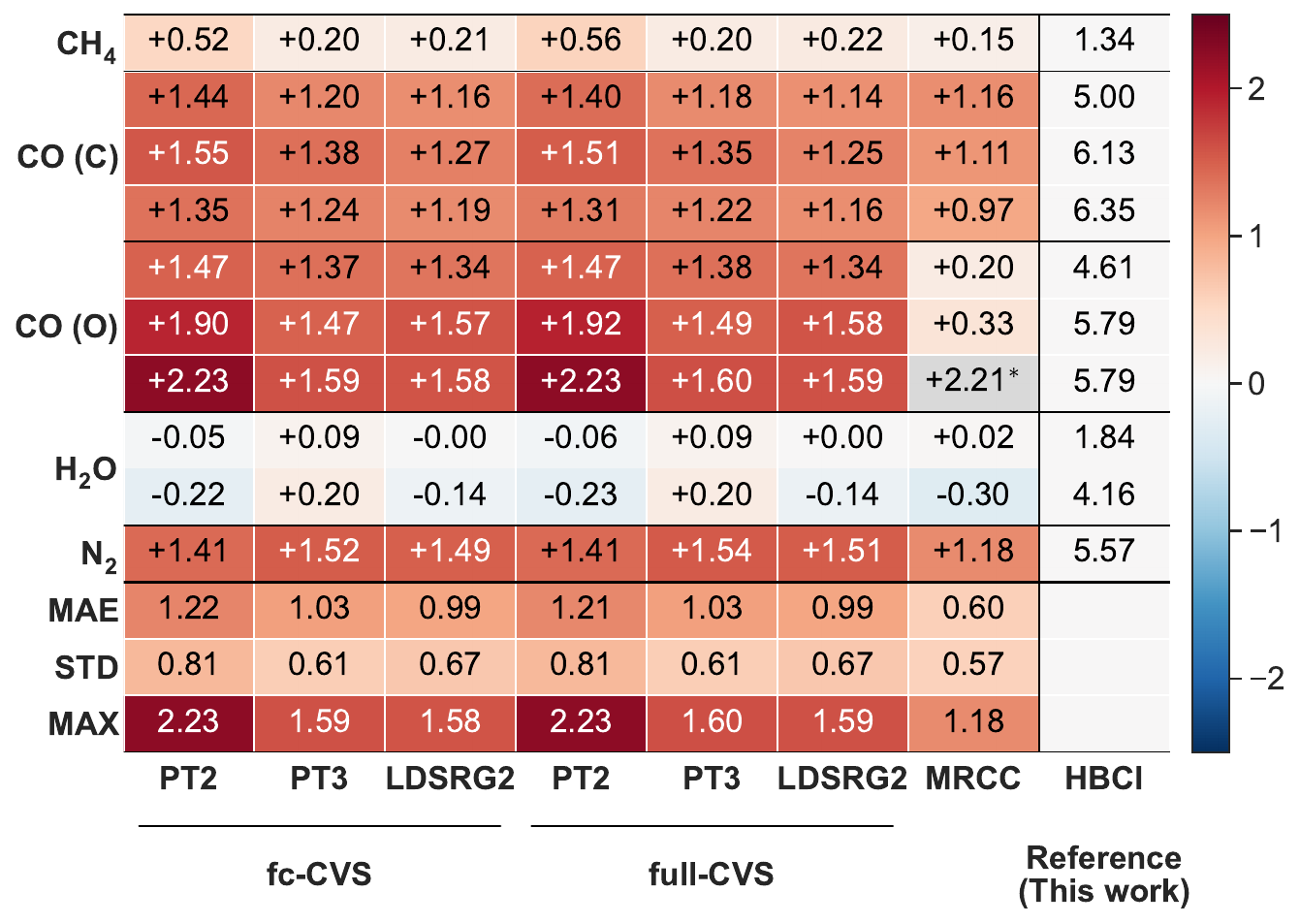} 
\caption{K-edge peak separation errors (in eV, w.r.t. HBCI) for EOM-DSRG methods [PT2 = DSRG-MRPT2, PT3 = DSRG-MRPT3, LDSRG(2) = MR-LDSRG(2)] computed using the full-CVS and fc-CVS schemes and $s = 0.5~E_{\mathrm{h}}^{-2}$. IH-FSMRCC (MRCC) results are taken from Ref.~\citenum{dutta.2014.10.1021/ct500285e}. $^{\ast}$The gray MRCC peak-separation entry involving the CO O K-edge $1\sigma\rightarrow4s$ transition is excluded from the MAE, STD, and MAX statistics as an outlier.}
\label{fig:dz_gap_error}
\end{figure*}

Next, we examine peak separations (PSs) in the core-excitation spectra, defined as the energy difference between a given transition and the lowest-energy peak for the same edge.
The PS errors are summarized in \cref{fig:dz_gap_error}.
As with the absolute excitation energies, higher-level MR-DSRG approximations improve the PSs on average, although the improvement is more modest.
At the same time, the PS errors are largely insensitive to the choice of CVS scheme due to cancellation of the nearly uniform fc-CVS shift within each edge.
Focusing on the full-CVS scheme, going from second- to third-order perturbation theory reduces the MAE from about 1.21 eV to 1.03 eV. 
Across the test set, EOM-DSRG-PT3 and EOM-LDSRG(2) yield very similar PSs, typically differing by less than 0.1 eV.
The IH-FSMRCC results give a smaller overall MAE of 0.60 eV for the nine PSs included in the comparison.

The PS errors strongly depend on the system and the edge considered.
The largest errors for the EOM-DSRG methods occur for the O K-edge of \ce{CO}, where the deviations reach approximately 2.2 eV.
\ce{CO} has also been identified as a challenging benchmark system in previous core-excitation studies.\cite{mazin.2023.10.1021/acs.jctc.3c00477}
We attribute these large PS errors in part to the limited active spaces used in the multireference calculations.

For \ce{CO}, the lowest core-excited state for each edge is dominated by a $1s\rightarrow\pi^{\ast}$ excitation, while the higher-lying states involve excitations from the corresponding core orbital to the $3s$, $3p_{\pi}$, or $4s$ orbitals.\cite{dutta.2014.10.1021/ct500285e, mazin.2023.10.1021/acs.jctc.3c00477}
The use of a limited active space leads these states to be treated unequally and creates an imbalance that has a limited effect on the absolute energies but becomes more significant in the PSs.

\begin{figure}[t]
\centering
\includegraphics[width=3.125in]{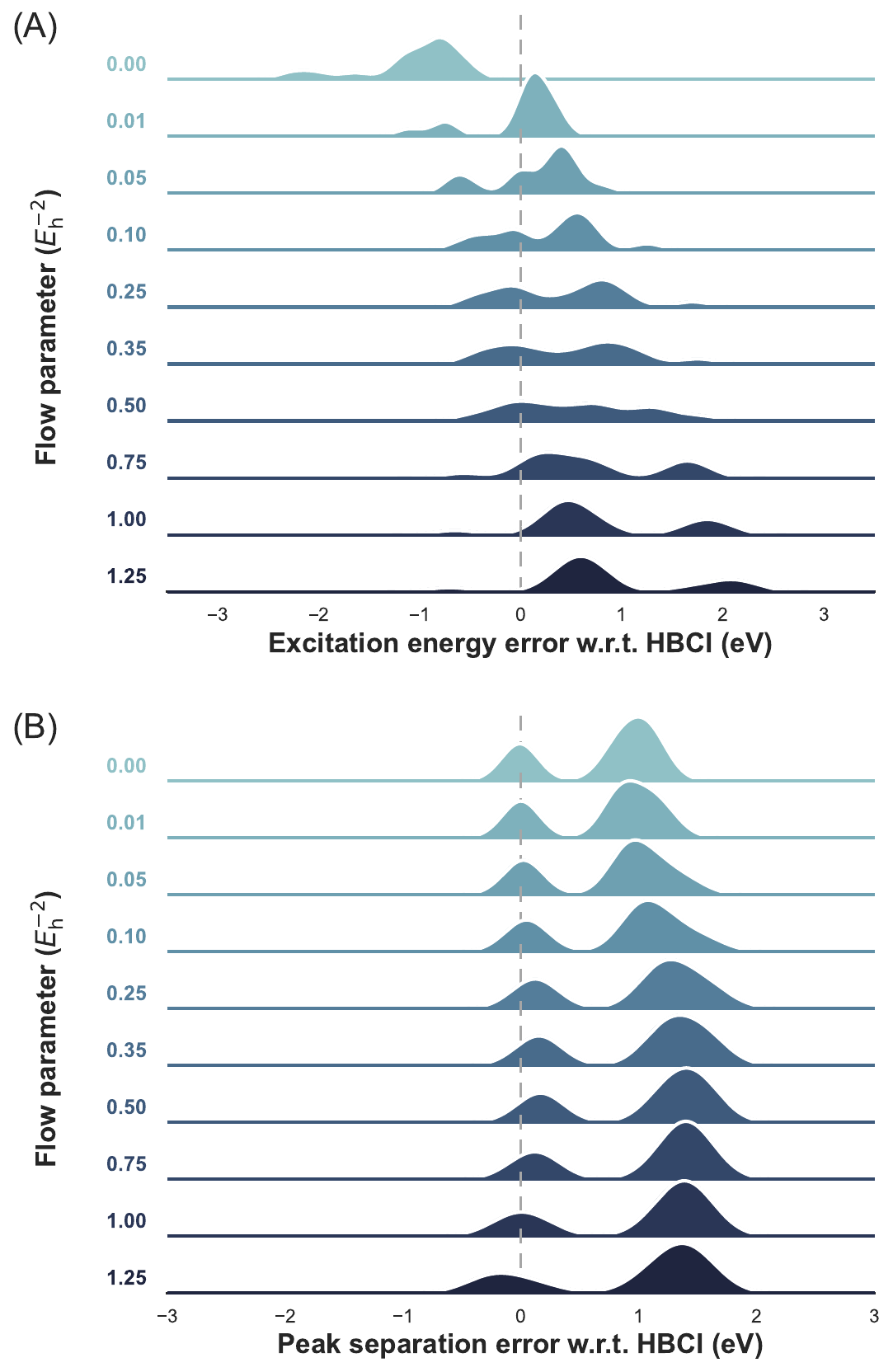} 
\caption{Dependence on the flow parameter $s$ of (A) core-excitation energy errors and (B) peak-separation errors computed with EOM-DSRG-PT3 for the set of 15 core-excited states considered in \cref{fig:dz_error}. All errors are relative to HBCI reference results.}
\label{fig:flow_error}
\end{figure}

Next, we examine how the flow parameter affects the error statistics of the EOM-DSRG core-excitation energies, focusing on the performance of the EOM-DSRG-PT3 method.
In the upper panel of \cref{fig:flow_error}, we show the distributions of excitation energy errors relative to HBCI for the 15 core-excited states considered in \cref{fig:dz_error}. 
At $s = 0$, EOM-DSRG-PT3 reduces to a CVS generalization of the fully internally contracted MRCISD method (CVS-fic-MRCISD) since the transformed Hamiltonian coincides with the bare Hamiltonian and the excitation manifolds coincide. 
As shown in \cref{fig:flow_error}, CVS-fic-MRCISD performs poorly for this test set and systematically underestimates the excitation energies, with a mean signed error (MSE) of $-1.09$ eV, an MAE of $1.09$ eV, and a standard deviation (STD) of $0.51$ eV.
Increasing the flow parameter reduces this systematic underestimation by incorporating additional dynamical correlation effects into the effective Hamiltonian. 
Among the flow parameters considered, the MAE reaches its minimum of $0.31$ eV at $s = 0.01~E_{\mathrm{h}}^{-2}$, while the MAE at $s = 0.50~E_{\mathrm{h}}^{-2}$ is $0.66$ eV. 
The error spread is smallest at $s = 0.05~E_{\mathrm{h}}^{-2}$, where the STD is $0.44$ eV, compared with $0.66$ eV at $s = 0.50~E_{\mathrm{h}}^{-2}$.
At larger flow parameters, some transitions are overestimated, leading to a broader error distribution.
Therefore, the flow parameter controls a tradeoff between reducing the average underestimation and avoiding state-dependent overestimation.

Next, we examine the flow parameter dependence of the PS errors, shown in the lower panel of \cref{fig:flow_error}.
Compared with the absolute core-excitation energies, the PSs are less sensitive to the value of the flow parameter.
Over the range of $s$ considered, the PS MAE varies from 0.69 to 1.03 eV.
The smallest MAE, 0.69 eV, is obtained at $s = 0$ (CVS-fic-MRCISD).
However, this does not indicate better overall performance, because CVS-fic-MRCISD significantly underestimates the absolute excitation energies.
Increasing $s$ generally leads to a moderate increase in the PS errors.
At $s = 0.50~E_{\mathrm{h}}^{-2}$, the PS MAE is $1.03$ eV.

Although $s = 0.01~E_{\mathrm{h}}^{-2}$ gives the smallest MAE for the absolute core-excitation energies in this benchmark, this favorable performance may partly reflect error cancellation.
To ensure the consistency with the treatment of the ground state, we retain the previously recommended value of $s = 0.50~E_{\mathrm{h}}^{-2}$ from the CVS-IP-EOM-DSRG benchmark study\cite{li.2025.10.1021/acs.jctc.5c01616} as a reasonable choice for predicting core-excitation energies.
This value substantially improves the absolute core-excitation energies with respect to $s = 0$, while keeping the PS errors within the same general range observed across the tested flow parameters.
At this value, EOM-DSRG-PT3 gives excitation energies with an MSE of $+0.55$ eV, an MAE of $0.66$ eV, and an STD of $0.66$ eV.

Finally, we compare the EOM-DSRG oscillator strengths with those obtained from HBCI.
The oscillator strengths are shown in parentheses in \cref{fig:dz_error}.
We find that the EOM-DSRG oscillator strengths are similar to the HBCI values, with the only exception being the \ce{CH4} $1a_1\rightarrow3p$ transition.
For this transition, all EOM-DSRG methods yield oscillator strengths of approximately 0.02, while HBCI gives a value approximately two to three times smaller (0.01).

Overall, the PT3 and LDSRG(2) treatments of dynamical correlation provide comparable and improved descriptions relative to the PT2 level.
Full-CVS is preferred because it retains correlation of the CVS electrons in the ground state, allowing the untruncated DSRG treatment to recover the FCI ground state as $s\to\infty$.
A flow parameter value of $s=0.50~E_{\mathrm h}^{-2}$ remains a reasonable choice for absolute excitation energies and peak separations.
All subsequent calculations therefore employ full-CVS with this flow parameter value.

We also benchmarked the EOM-DSRG methods with the aug-cc-pCVTZ basis set against established approaches, including SR-ADC, MR-ADC, EOM-CCSD, IH-FSMRCC, using experimental transition energies as a reference.
Because this comparison uses vertical excitation energies from finite basis sets and neglects vibronic and relativistic effects, it is intended primarily as a qualitative assessment of the methods' relative performance and is only reported in the Supporting Information.

\subsection{Potential energy curves of \ce{N2}}
\label{sec:pes}

In this section, we apply the EOM-DSRG methods to compute the potential energy curve (PEC) of the $\ce{N2}(1\sigma_u^{-1}1\pi_g^{1})~^1\Pi_u$ core-excited state.
A key advantage of the MR-DSRG formalism is its ability to produce smooth and qualitatively correct PECs while avoiding intruder states.
With the core-intensive modification, the ground-state MR-DSRG calculation is also expected to be intruder-free and continuous along a bond dissociation coordinate.\cite{li.2025.10.1021/acs.jctc.5c01616}
In the EOM-DSRG step, however, the excited-state PECs can in principle exhibit discontinuities if the number of orthogonalized excitation operators changes with geometry.\cite{li.2025.10.1063/5.0261000, zhao.2025.10.1021/acs.jctc.5c00992}
In practice, we find that the thresholds used throughout this work are sufficiently tight, and all computed PECs remain smooth over the geometries considered.

We first benchmark the EOM-DSRG methods using HBCI as the reference.
The HBCI calculations use a variational selection threshold of $\epsilon_1=10^{-4}~E_{\mathrm h}$ and a perturbative screening threshold of $\epsilon_2=5\times10^{-6}~E_{\mathrm h}$ at all bond distances. 
CASSCF molecular orbitals are used for these HBCI calculations, with a full-valence (10e, 8o) active space.
No extrapolation is applied to these HBCI energies, and we estimate the remaining error to be on the order of 0.2 eV based on the extrapolation at the equilibrium geometry (see the Supporting Information).
As an additional point of comparison, we also perform state-specific GAS-DSRG calculations with different MR-DSRG truncation levels.
The high-level GAS-LDSRG(2) approach has previously been used to benchmark response-type methods for core-excitation and core-ionization energies.\cite{mazin.2023.10.1021/acs.jctc.3c00477, li.2025.10.1021/acs.jctc.5c01616}
All calculations use the aug-cc-pCVDZ basis set, and relativistic effects are not included.
The EOM-DSRG calculations employ a full-valence CASSCF(10e,8o) reference, whereas the GAS-DSRG calculations directly target core-excited states using a GASSCF(3e,2o;11e,8o) reference, modeling a hole in the nitrogen 1s core level and a particle in the valence 2s and 2p orbitals.

\begin{figure}[!htb]
\includegraphics[width=3.25in]{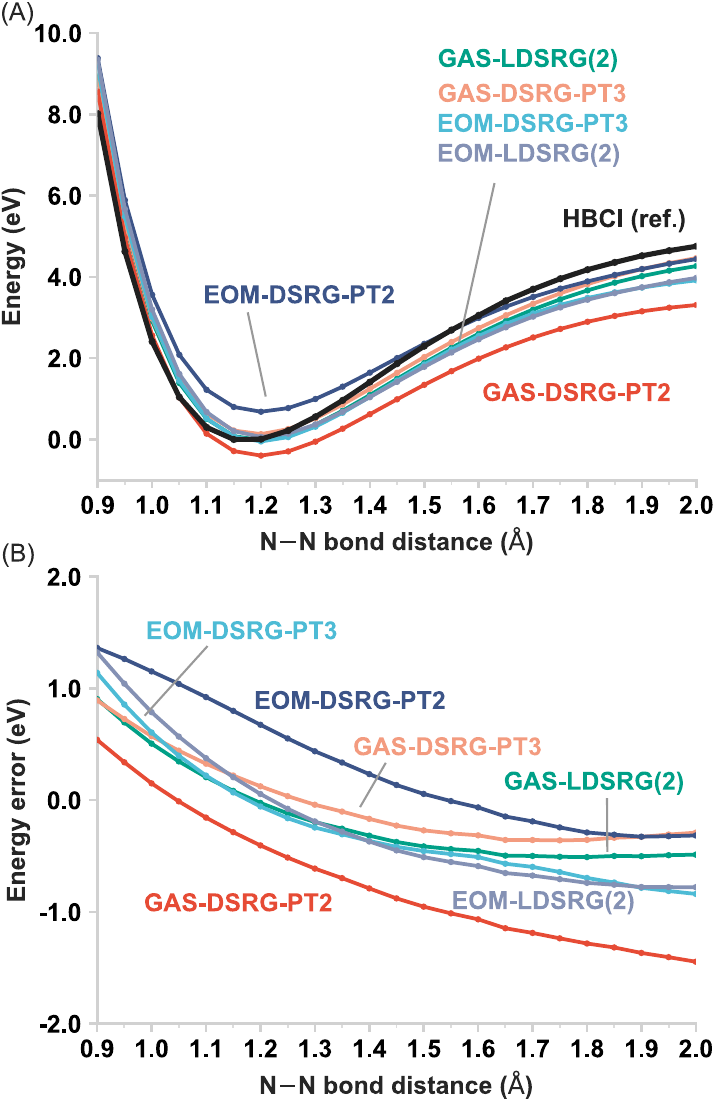}
\caption{Potential energy curves (A) and errors relative to HBCI (B) for the $\ce{N2}(1\sigma_u^{-1}1\pi_g^{1})~^1\Pi_u$ state computed with different levels of theory using the aug-cc-pCVDZ basis set. For each method, a uniform energy shift is applied to all curves to align the ground-state energy minimum to that of HBCI. Additionally, in (A), the vertical axis is shifted to make the HBCI core-excited curve energy minimum equal to zero.}
\label{fig:n2_pes_dz_cex}
\end{figure}

The PECs and corresponding error curves are shown in \cref{fig:n2_pes_dz_cex}.
Both the state-specific GAS-DSRG and response-type EOM-DSRG methods provide qualitatively correct PECs.
Among the GAS-DSRG methods, the PT3 and LDSRG(2) truncation schemes give the smallest nonparallelity error (NPE), 1.25 and 1.41 eV, defined as:
\begin{equation}
	\mathrm{NPE} = \max_{x\in X}[\Delta E(x)] - \min_{x\in X}[\Delta E(x)]
\end{equation}
where $\Delta E(x)$ denotes the error relative to the reference energy at geometry $x$, and $X$ is the set of geometries considered.
In comparison, GAS-DSRG-PT2 exhibits a substantially larger NPE of 1.99 eV.
This trend reverses in the EOM-DSRG methods, where the PT2 scheme gives the smallest NPE (1.69 eV) and the smallest MAE within this family.
In contrast, EOM-DSRG-PT3 and EOM-LDSRG(2) give NPEs of 1.98 and 2.10 eV, respectively.
Overall, the EOM-DSRG methods qualitatively reproduce the shape of the PEC from the state-specific GAS-DSRG methods and, as expected, introduce slightly larger errors.

\begin{figure}[!htb]
\includegraphics[width=3.25in]{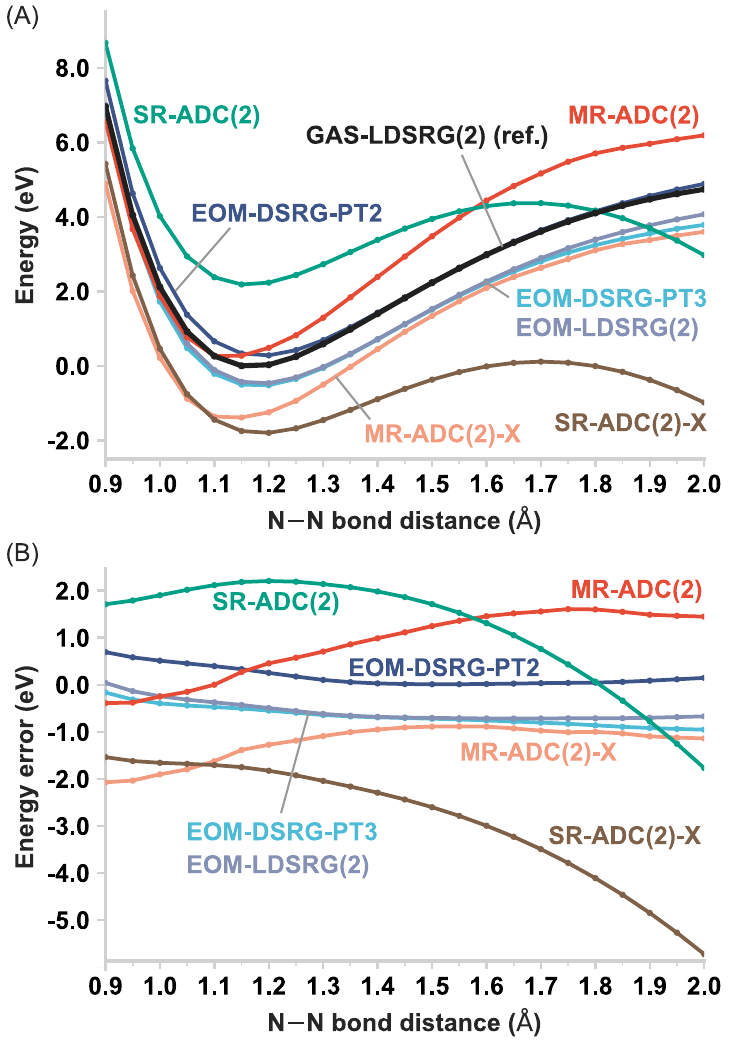}
\caption{Potential energy curves (A) and errors relative to GAS-LDSRG(2) (B) for the $\ce{N2}(1\sigma_u^{-1}1\pi_g^{1})~^1\Pi_u$ state computed with different levels of theory using the cc-pCVQZ-DK basis set and the one-electron spin-free X2C relativistic treatment.
For each method, a uniform energy shift is applied to all curves to align the ground-state minimum energy to that of GAS-LDSRG(2). Additionally, in (A), the vertical axis is shifted to make the GAS-LDSRG(2) core-excited curve energy minimum equal to zero.}
\label{fig:n2_pes_cex}
\end{figure}

Next, we compare the EOM-DSRG methods against SR/MR-ADC methods using GAS-LDSRG(2) energies as an approximate high-level reference.
The SR/MR-ADC results are taken from Ref.~\citenum{mazin.2023.10.1021/acs.jctc.3c00477}.
Although GAS-LDSRG(2) was first applied to this system in Ref.~\citenum{huang.2022.10.1021/acs.jctc.1c00884}, we recomputed the entire GAS-LDSRG(2) PEC in the present work to provide a consistent reference dataset.
Because the SR/MR-ADC data used in this comparison are not directly available from Ref.~\citenum{mazin.2023.10.1021/acs.jctc.3c00477}, we provide them, with permission from the authors, in the separate CSV ZIP archive accompanying the Supporting Information, together with the GAS-DSRG and EOM-DSRG potential energy curves.
All calculations employ the cc-pCVQZ-DK basis set together with a spin-free one-electron X2C treatment of scalar relativistic effects.\cite{dyall.2001.10.1063/1.1413512, liu.2009.10.1063/1.3159445}
The MR-ADC and EOM-DSRG calculations use a full-valence CASSCF(10e,8o) reference, whereas the GAS-DSRG calculations employ a GASSCF(3e,2o;11e,8o) reference.
The PECs and corresponding error curves are shown in \cref{fig:n2_pes_cex}.
Overall, the multireference methods give qualitatively correct PECs, while the SR-ADC methods significantly deviate from the GAS-LDSRG(2) reference at stretched bond distances, leading to large NPEs (of the order of 4 eV).
Among the multireference methods, the EOM-DSRG approaches give the smallest NPEs.
EOM-DSRG-PT2 gives the lowest NPE (0.68 eV), and while it slightly overestimates the energy near equilibrium ($r(\mathrm{N-N}) < 1.3~\mathrm{\AA}$), it closely follows the GAS-LDSRG(2) reference at longer bond distances.
EOM-DSRG-PT3 and EOM-LDSRG(2) generally underestimate the energy along the PEC, but their errors remain smooth and moderate over the full bond-distance range, giving slightly larger NPEs of 0.79 and 0.76 eV, respectively.
In this comparison, the MR-ADC methods generally show larger NPEs than the EOM-DSRG methods.
These results provide further evidence that EOM-DSRG can accurately predict core-excited state potentials even along dissociative pathways, with NPEs below 0.8 eV relative to the high-level GAS-LDSRG(2) reference.

\subsection{Jahn--Teller dynamics of methane cation}
\label{sec:dynamics}
We conclude this section by demonstrating an application of the EOM-DSRG to the simulation of the time-resolved carbon K-edge spectrum of \ce{CH4+} during nuclear relaxation following strong-field ionization of methane.
\ce{CH4+} is one of the simplest system that undergoes symmetry-breaking driven by Jahn--Teller (JT) distortion,\cite{jahn.1937.10.1098/rspa.1937.0142} and has therefore served as a model system for studying ultrafast dynamical pathways experimentally and theoretically.\cite{ridente.2023.10.1126/science.adg4421,zinchenko.2023.10.1063/4.0000217,worner.2006.10.1103/PhysRevLett.97.173003, worner.2007.10.1063/1.2712840, worner.2007.10.1063/1.2716394, grutter.2009.10.1063/1.3157210, gong.2023.10.1038/s41467-023-40120-4, paddon-Row.2002.10.1021/ja00311a078, mondal.2025.10.1063/5.0252880, knight.1984.10.1021/ja00324a066}
Sudden ionization of methane leads to the formation of a hole in the triply degenerate $1\mathrm{t}_2$ orbital, which drives JT distortion of \ce{CH4+} toward an intermediate lower symmetry $\mathrm{D_{2d}}$ structure before reaching its $\mathrm{C_{2v}}$ equilibrium structure with two elongated and two shortened C--H bonds.\cite{blavier.2021.10.1021/acs.jpca.1c06431, frey.1988.10.1063/1.454101, goncalves.2021.10.1039/d1cp01029h, mondal.2011.10.1063/1.3658641, mondal.2014.10.1021/ct500388k}

Recent carbon K-edge attosecond transient absorption spectroscopy (ATAS) experiments\cite{ridente.2023.10.1126/science.adg4421} showed that the lowest C(1s) $\rightarrow$ singly occupied molecular orbital (SOMO) transition is a sensitive probe of JT relaxation.
By analyzing the experimental ATAS signal, this study estimated a JT relaxation time of ca. 10 fs.
In particular, this transition undergoes a blue shift as the smallest H--C--H angle decreases, allowing the symmetry breaking from the $\mathrm{T_d}$ geometry to be followed in real time.
After the initial distortion, the same signal exhibits damped oscillations, compatible with coherent nuclear motion, followed by intramolecular vibrational energy redistribution (IVR), where energy flows from the initially activated mode into other vibrational modes.
However, because previous studies focused primarily on transitions from the C(1s) to the SOMO and LUMO orbitals,\cite{ridente.2023.10.1126/science.adg4421, zinchenko.2023.10.1063/4.0000217, marin.2026.10.1021/jacs.6c07197} leaving the spectroscopic signatures of the other vibrational modes involved in the IVR process largely unexplored.
In this section, we use EOM-DSRG to extend ATAS simulations to eight core-excited states along \textit{ab initio} molecular dynamics (AIMD) trajectories and examine the high-energy region of the spectrum to identify spectroscopic signatures associated with the vibrational modes participating in IVR.

We sample 50 initial nuclear geometries and velocities from neutral methane.
After vertical ionization, these initial conditions are propagated on the \ce{CH4+} ground-state PEC for 150 time steps ($\sim$72 fs total simulation time) using the Velocity Verlet algorithm, neglecting nonadiabatic transitions.
Details of the AIMD simulations are provided in ref.~\citenum{marin.2026.10.1021/jacs.6c07197}.

At each AIMD snapshot, we compute the core-excitation spectrum of \ce{CH4+} using EOM-DSRG-PT3 with a CASSCF (7e,8o) reference, the cc-pCVTZ-DK basis set, and the scalar one-electron spin-free X2C relativistic treatment.\cite{dyall.2001.10.1063/1.1413512, liu.2009.10.1063/1.3159445}
For the doublet \ce{CH4+} reference, the $M_S = \pm 1/2$ components are equally weighted in the spin-multiplet ensemble described above.
In total, we performed 7500 EOM-DSRG-PT3 calculations.
We classify the computed core-excited states according to their dominant orbital character as C(1s) $\rightarrow$ SOMO, C(1s) $\rightarrow$ LUMO, and higher-lying C(1s) $\rightarrow$ LUMO+$n$ transitions, with $n = 1,\ldots,6$.
For each category, we monitor the intensity-weighted average energy (IWAE),
\begin{equation}
	\bar{\omega}(t) = \frac{\sum_m \sum_{\alpha \in \mathcal{C}} f_{\alpha}^{(m)}(t)\omega_{\alpha}^{(m)}(t)}{\sum_m \sum_{\alpha \in \mathcal{C}} f_{\alpha}^{(m)}(t)},
\end{equation}
where $m$ labels the AIMD trajectory, $\mathcal{C}$ denotes a given transition category, and $\omega_{\alpha}^{(m)}(t)$ and $f_{\alpha}^{(m)}(t)$ are the excitation energy and oscillator strength of state $\alpha$ for trajectory $m$ at time $t$, respectively.
For each AIMD snapshot, we also compute reference transition energies and oscillator strengths for the first two core excitations of \ce{CH4+} [C(1s) $\rightarrow$ SOMO and C(1s) $\rightarrow$ LUMO] using GAS-DSRG-PT3 with a GASSCF(1e,1o;8e,8o) reference.
These GAS-DSRG calculations employ the same basis set and scalar relativistic treatment as the EOM-DSRG-PT3 calculations.

\begin{figure*}[!htb]
\includegraphics[width=6.25in]{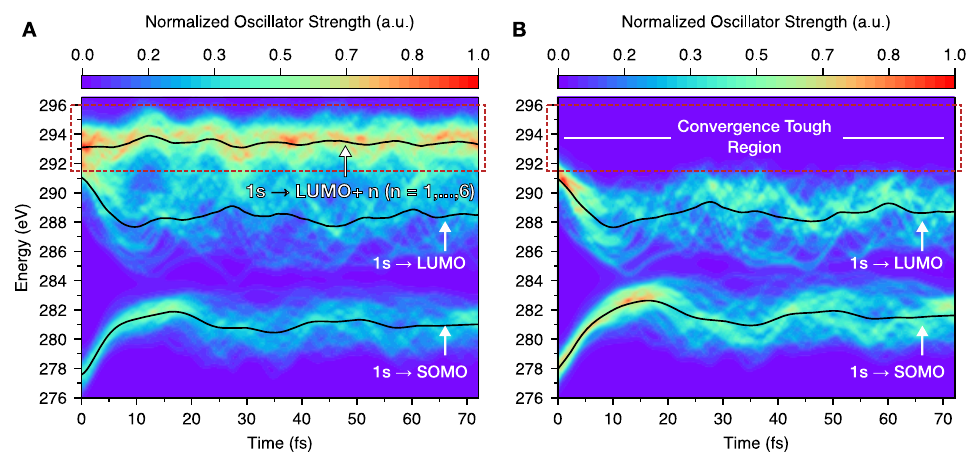}
\caption{Carbon K-edge transient absorption spectrum of \ce{CH4+} computed at the (A) EOM-DSRG-PT3 and (B) GAS-DSRG-PT3 levels of theory. Intensity-weighted average energy (IWAE) signals for the core-to-SOMO, core-to-LUMO, and  core-to-LUMO+$n$ ($n = 1, \dots ,6$). The high-energy region giving rise to the core-to-LUMO+$n$ ($n = 1, \dots ,6$) signal is indicated by the dotted red box.}
\label{fig:xtas_eom_gas}
\end{figure*}

The C K-edge time-resolved spectrum computed with EOM-DSRG-PT3 and GAS-DSRG-PT3 is shown in \cref{fig:xtas_eom_gas}.
We first assess the reliability of the EOM-DSRG transient spectrum by comparing the lowest two transitions with the GAS-DSRG results.
For the C(1s) $\rightarrow$ SOMO transition, the two methods show the same initial blue shift followed by damped oscillations, consistent with previous experimental and theoretical studies.
For the C(1s) $\rightarrow$ LUMO transition, EOM-DSRG-PT3 and GAS-DSRG-PT3 also give similar average peak positions.
However, the GAS-DSRG-PT3 time-resolved spectra show discontinuities for several trajectories, likely due to root-flipping (and washed out in the IWAE plots by averaging).
This behavior reflects a general challenge for state-specific methods when several near-degenerate states must be described with a consistent active space along a nuclear trajectory.

\begin{figure}[t]
\includegraphics[width=3.125in]{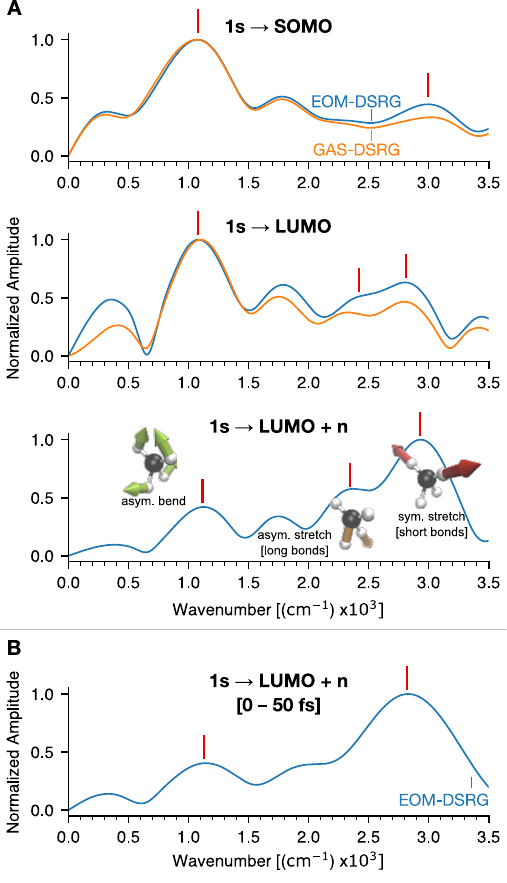}
\caption{A) Fourier transform of the IWAE signals from the carbon K-edge transient absorption spectrum of \ce{CH4+} computed at the EOM-DSRG-PT3 (blue) and GAS-DSRG-PT3 (orange) levels of theory. B) Fourier transform for the first 50 fs of the core-to-LUMO+$n$ IWAE signal computed at the EOM-DSRG-PT3  level of theory. Major frequencies across all Fourier transformed signals and their respective \ce{CH4+} vibrational modes are indicated with red markers.}
\label{fig:xtas_fft}
\end{figure}

The Fourier transform of the IWAE signals, shown in \cref{fig:xtas_fft} A, further supports the agreement between the two methods.
For the C(1s) $\rightarrow$ SOMO transition, EOM-DSRG-PT3 and GAS-DSRG-PT3 yield nearly identical Fourier spectra.
The dominant peak appears near $1100$ cm$^{-1}$ and corresponds to the asymmetric scissoring mode, while a weaker isolated peak near $3000$ cm$^{-1}$ is assigned to the symmetric stretching mode of the short C--H bonds in \ce{CH4+}.
The two methods also give similar frequency profiles for the C(1s) $\rightarrow$ LUMO IWAE signal.
This signal contains a major peak near $1100$ cm$^{-1}$, again associated with the asymmetric scissoring mode, as well as two broader features in the $2200$--$3000$ cm$^{-1}$ region that are assigned to C--H stretching modes of \ce{CH4+}.
Overall, these results show that EOM-DSRG-PT3 reproduces the low-energy XTAS dynamics obtained from GAS-DSRG-PT3 while avoiding energy discontinuities.

We next examine the more challenging C(1s) $\rightarrow$ LUMO+$n$ ($n = 1,\ldots,6$) transitions that fall in the 291--296 eV energy window.
These higher-energy states are difficult to describe with a fixed GAS active space owing to the contribution of several antibonding and Rydberg-like orbitals, whose relative ordering can change along the trajectory.
As a result, GAS-DSRG calculations that include these higher-lying core-excited states encounter convergence problems.
In contrast, EOM-DSRG-PT3 computes these states using the same reference as for the lower-energy transitions, providing a continuous description of the broader carbon K-edge response of \ce{CH4+}, as shown in \cref{fig:xtas_eom_gas}~A.

The bottom panel of \cref{fig:xtas_fft}~A shows the Fourier transform of the IWAE for transitions in the high-energy manifold.
Compared to the low-energy transitions to the SOMO and LUMO, the C(1s) $\rightarrow$ LUMO+$n$ manifold shows more clearly resolved peaks near $2400$ and $3000$ cm$^{-1}$.
These higher-frequency features correspond to asymmetric stretching modes of the long C--H bonds and symmetric stretching of the short C--H bonds, respectively.
We also examine the Fourier transform over a shorter time window (0--50 fs), shown in \cref{fig:xtas_fft}~B.
In this case, the asymmetric-stretching peak around $2400$ cm$^{-1}$ is no longer observed, suggesting that this mode becomes prominent only at later times.
This behavior is consistent with an IVR process in which energy transfers from the initially activated JT mode to the long-bond asymmetric stretching mode through anharmonic coupling.

This analysis shows that the high-energy XTAS region contains spectroscopic signatures of C--H stretching motions that are largely absent from the isolated low-energy transitions.
While the initial JT distortion is dominated by asymmetric scissoring motion tracked by transitions to the SOMO and LUMO orbitals, the higher-energy core-excited states report on C--H stretching motions, providing a more detailed assessment of the IVR process in \ce{CH4+}.

\section{Conclusions}
In this work, we present a core-valence separated electronic-excitation equation-of-motion-driven similarity renormalization group method (CVS-EE-EOM-DSRG) for computing core-excitation energies and X-ray transient absorption spectra (XTAS).
Following our previous CVS-IP-EOM-DSRG study,\cite{li.2025.10.1021/acs.jctc.5c01616} we employ a modified ground-state MR-DSRG formalism in which projective equations are solved for the core-virtual singles amplitudes, ensuring rigorous core intensivity of the resulting excitation energies.
In addition, near-exact reference results are generated using a new open-source implementation of heat-bath configuration interaction (HBCI) developed in this work, which supports restrictions on electron creation and/or annihilation in arbitrary orbital spaces to enable efficient simulations of core-level spectroscopies.

Three variants of CVS-EE-EOM-DSRG are developed based on different approximate treatments of the parent state: CVS-EE-EOM-DSRG-PT2/3, based on the perturbative DSRG-MRPT2/3 approaches, and CVS-EE-EOM-LDSRG(2), based on the iterative MR-LDSRG(2) scheme.
These methods are benchmarked against near-exact CVS-HBCI vertical core-excitation energies for a set of small molecules at their equilibrium geometries and the potential energy curve of the $(1\sigma_u^{-1}1\pi_g^{1})~^1\Pi_u$ state of \ce{N2}.
This benchmark also examines two variants of the core-valence separation technique and the effect of the DSRG flow parameter $s$.

A comparison with CVS-HBCI reference results shows that CVS-EE-EOM-LDSRG(2) and CVS-EE-EOM-DSRG-PT3 perform similarly and yield accurate core-excitation energies (MAEs of 0.73 and 0.66 eV), while CVS-EE-EOM-DSRG-PT2 is generally less accurate and gives significantly larger errors for some systems (MAE of 1.20 eV).
Compared with other single-reference and multireference methods, CVS-EE-EOM-LDSRG(2) and CVS-EE-EOM-DSRG-PT3 give small errors in absolute excitation energies and provide smooth, accurate potential energy curves.

As an example application, we apply CVS-EE-EOM-DSRG-PT3 to study the Jahn--Teller (JT) relaxation dynamics of \ce{CH4+}.
We simulate the carbon K-edge XTAS of \ce{CH4+} following strong-field ionization of methane and find that CVS-EE-EOM-DSRG-PT3 reproduces the behavior of the C(1s) $\rightarrow$ SOMO and C(1s) $\rightarrow$ LUMO bands in the transient spectrum from high-level state-specific GAS-DSRG-PT3, while avoiding discontinuities that likely arise from root-flipping problems in the state-specific calculations.
By computing higher-lying C(1s) $\rightarrow$ LUMO+$n$ transitions, which were previously found difficult to access with multistate GAS-DSRG methods, we identify spectroscopic handles that report on vibrational energy transfer from the initially activated JT modes to the long-bond asymmetric stretching mode through anharmonic coupling.
These results provide a more detailed view of intramolecular vibrational energy redistribution in \ce{CH4+}.\cite{ridente.2023.10.1126/science.adg4421, zinchenko.2023.10.1063/4.0000217, marin.2026.10.1021/jacs.6c07197}

Overall, the results presented here are encouraging and demonstrate the utility of CVS-EE-EOM-DSRG for interpreting time-resolved X-ray absorption spectra and probing ultrafast dynamics.
In particular, the DSRG-MRPT3 level of theory balances accuracy and computational efficiency.
The near-exact reference data generated in this work should also be valuable for future benchmark studies.
Although this work formulates a more general EE-EOM-DSRG framework, the present implementation focuses on its CVS variant. 
Future efficient implementations of the general EE-EOM-DSRG formalism will enable applications to UV/vis spectroscopy and resonant inelastic X-ray scattering processes.

\section*{Acknowledgements}
We thank Ilia Mazin for sharing the MR-ADC results.
This research was supported by the U.S. National Science Foundation under award number CHE-2312105.
S.L. was supported to develop the \textsc{NiuPy} package by the National Science Foundation and the Molecular Sciences Software Institute under Grant No. CHE-2136142.
We acknowledge the use of ChatGPT Pro (OpenAI) to improve the grammar, phrasing, and formatting of the manuscript.

\section*{Data Availability}
The code used to generate the data is implemented in the \textsc{Forte} and \textsc{NiuPy} packages, which are freely available at https://github.com/evangelistalab/forte and https://github.com/shuhangli98/niupy. 
All data generated in this study, except for the \ce{CH4+} dynamics and time-resolved spectra, are available in the Supporting Information.
Data not included are available from the authors upon request.

\section*{Supporting Information}
A PDF document describing the active spaces and comparison with experiment, and a separate ZIP archive of CSV files containing single-point core-excitation energies and potential energy curves of \ce{N2} computed using various methods.

\appendix
\setcounter{equation}{0}
\renewcommand{\theequation}{A\arabic{equation}}

\section{Implementation of CVS-HBCI}
\label{app:hbci}
Heat-bath configuration interaction (HBCI) is a selected CI method that can systematically converge to full CI results for CI spaces that are much larger than traditionally tractable.\cite{holmes.2016.10.1021/acs.jctc.6b00407,sharma.2017.10.1021/acs.jctc.6b01028}
Multiple roots can be computed at the same time in the HBCI framework.\cite{holmes.2017.10.1063/1.4998614}
HBCI achieves its efficiency by exploiting the sparsity inherent in most CI expansions, and has been a method of choice for generating near-FCI benchmarks.
Here we will illustrate the simple algorithmic changes required to efficiently compute core-excitation energies with HBCI through a core-valence separation scheme, which we refer to as CVS-HBCI.

For each target state $k$, HBCI represents the normalized variational wave function as
\begin{equation}
\label{eq:hbci-state-review}
\ket{\Psi_k^{\mathrm{var}}}=\sum_{I\in\mathcal{V}}c_{I}^{(k)}\ket{I},
\qquad \sum_{I\in\mathcal{V}}|c_{I}^{(k)}|^2=1.
\end{equation}
Here, $\mathcal{V}$ is the variational determinant space, $\ket{I}$ is a Slater determinant constructed from a common orthonormal orbital basis, and $c_{I}^{(k)}$ is its CI coefficient.
We write $\ket{I}=\ket{I_\alpha}\otimes\ket{I_\beta}$, where $I_\alpha$ and $I_\beta$ specify the occupied $\alpha$ and $\beta$ spin orbitals.
Diagonalizing $H_{IJ}=\braket{I|\hat{H}|J}$ within $\mathcal{V}$ gives the variational energy $E_{\mathrm{var}}^{(k)}$ and coefficients $c_{I}^{(k)}$.

The variational space $\mathcal{V}$ is expanded by adding connected determinants $J\notin\mathcal{V}$ that satisfy
\begin{equation}
\label{eq:hbci-selection-review}
|H_{JI}|C_I>\epsilon_1, \qquad C_I=\max_k|c_{I}^{(k)}|.
\end{equation}
Here, $C_I$ is the largest absolute CI coefficient of determinant $I$ among the target states.
This criterion is applied to both single and double excitations.
The selection and diagonalization steps are repeated until the variational calculation converges.

The second-order Epstein--Nesbet correction for state $k$ is given by
\begin{equation}
\label{eq:hbci-pt2-review}
\Delta E_{\mathrm{PT2}}^{(k)} = \sum_{J\in\mathcal{Q}} \frac{\left|\sum_{I\in\mathcal{V}}H_{JI}c_{I}^{(k)}\right|^2}{E_{\mathrm{var}}^{(k)}-H_{JJ}},
\end{equation}
where $\mathcal{Q}$ contains external determinants satisfying $|H_{JI}|C_I>\epsilon_2$, with $\epsilon_2<\epsilon_1$, and the corrected total energy is $E_{\mathrm{tot}}^{(k)}=E_{\mathrm{var}}^{(k)}+\Delta E_{\mathrm{PT2}}^{(k)}$.

To model core-excited states, we can provide an initial guess that contains the desired occupancy pattern in certain relevant core orbitals, and then freeze the occupancy of those core orbitals, \textit{i.e.}, prevent them from being excited into or annihilated from.
Single excitations are enumerated over the allowed occupied and unoccupied orbitals, and their matrix elements are evaluated using the Slater--Condon rules before applying \cref{eq:hbci-selection-review}.

The efficient selection process of HBCI owes to the fact that the two-electron integrals are pre-sorted. This allows the fast generation of a new doubly excited determinant starting from a determinant in the variational space.
To generate doubly excited determinants, the matrix element $\braket{I|\hat{H}|J}$ can be efficiently computed by first writing a determinant $\ket{J}$ as a direct product of an $\alpha$-string and a $\beta$-string, $\ket{J}=\ket{J_{\alpha}}\otimes\ket{J_{\beta}}$.
Since the non-relativistic electronic Hamiltonian is spin-conserving, only determinants that differ by two $\alpha$ occupations, two $\beta$ occupations, or one $\alpha$ and one $\beta$ occupation can be coupled by $\hat{H}$.
In the same-spin case (we here show the $\alpha$ case without loss of generality), we can write
\begin{equation}
    \label{eq:hbci-alpha}
    \braket{I|\hat{H}|J} = \frac{1}{4}\sum_{pqrs}\braket{pq||rs}\bra{I_{\alpha}}\hat{a}^{p\alpha}\hat{a}^{q\alpha}\hat{a}_{s\alpha}\hat{a}_{r\alpha}\ket{J_{\alpha}}\otimes\braket{I_{\beta}|J_{\beta}},
\end{equation}
which suggests an algorithm where, given a determinant $\bra{I}$, we can loop over tuples, $(p,q)$ of its $\alpha$-occupied orbitals, and query a map $\mathcal{V}_{\mathrm{ss}}$, given by $(p,q)\mapsto\{|\braket{pq||rs}|,(r,s)\}$, whose values are sorted in descending order of $|\braket{pq||rs}|$.
A new determinant $\ket{J}$ can then be generated by applying the sequence of creation and annihilation operators to $\ket{I_{\alpha}}$ as
\begin{equation}
    \ket{J}=\hat{a}^{r\alpha}\hat{a}^{s\alpha}\hat{a}_{q\alpha}\hat{a}_{p\alpha}\ket{I_{\alpha}}\otimes\ket{I_{\beta}}
\end{equation}
For a fixed parent determinant, the search for new variational determinants stops when $|\braket{pq||rs}|C_I\leq\epsilon_1$.
When variational selection and PT2 screening are performed together, the search continues to the smaller threshold $\epsilon_2$.

Likewise, in the opposite-spin case, we can write
\begin{equation}
    \braket{I|\hat{H}|J} = \sum_{pqrs}\braket{pq|rs}\bra{I_{\alpha}}\hat{a}^{p\alpha}\hat{a}_{r\alpha}\ket{J_{\alpha}}\otimes\braket{I_{\beta}|\hat{a}^{q\beta}\hat{a}_{s\beta}|J_{\beta}}.
\end{equation}
Here, given a determinant $\bra{I}$, we can first loop over the tuples, $(p,r)$, of its $\alpha$-occupied and $\alpha$-unoccupied orbitals and query another map $\mathcal{V}_{\mathrm{os}}=(p,r)\mapsto\{|\braket{pq|rs}|,(q,s)\}$, this time with its values sorted in descending order of $|\braket{pq|rs}|$.
A new determinant $\ket{J}$ can then be generated by taking the direct product of two singly excited strings, as follows:
\begin{equation}
    \ket{J}=(\hat{a}^{r\alpha}\hat{a}_{p\alpha}\ket{I_{\alpha}})\otimes(\hat{a}^{s\beta}\hat{a}_{q\beta}\ket{I_{\beta}}),
\end{equation}
The opposite-spin list is screened in the same way, using $|\braket{pq|rs}|C_I$ and the threshold appropriate to variational selection or PT2 screening.

With the above algorithm for generating double excitations, core-excited states can be modeled by forbidding certain classes of determinants from ever being generated.
We first define a set of CVS orbitals $\mathbf{I}$ and construct initial determinants that represent all allowed core occupations, with at least one hole in $\mathbf{I}$.
All initial determinants remain in the variational space throughout the calculation.
During determinant generation, we forbid both creation and annihilation in $\mathbf{I}$, so each new determinant retains the core occupations of its parent.
These restrictions prevent the generation of determinants with fully occupied CVS orbitals and avoid variational collapse into the valence manifold.
Excitations outside the CVS orbitals remain unrestricted.

The restriction of creation and annihilation involving given sets of orbitals $\mathbf{O}_{\mathrm{c}}$ (frozen creation) and $\mathbf{O}_{\mathrm{a}}$ (frozen annihilation) (they can be in general different) can be achieved by the following:
\begin{enumerate} 
    \item in the map $\mathcal{V}_{\mathrm{ss}}$, remove all entries with tuples $(r,s)$ where either $r\in\mathbf{O}_{\mathrm{c}}$ or $s\in\mathbf{O}_{\mathrm{c}}$
    \item in the map $\mathcal{V}_{\mathrm{os}}$, remove all entries with tuples $(q,s)$ where either $q\in\mathbf{O}_{\mathrm{a}}$ or $s\in\mathbf{O}_{\mathrm{c}}$
    \item in the same-spin double loop over occupied orbitals $p$ and $q$, skip all iterations where either $p\in\mathbf{O}_{\mathrm{a}}$ or $q\in\mathbf{O}_{\mathrm{a}}$
    \item in the opposite-spin double loop over occupied orbitals $p$ and unoccupied orbitals $r$, skip all iterations where either $p\in\mathbf{O}_{\mathrm{a}}$ or $r\in\mathbf{O}_{\mathrm{c}}$
\end{enumerate}

With these modifications, one could compute the singly core-excited electronic state with the standard HBCI algorithm paired with a standard iterative eigensolver, without resorting to, for example, energy shifts.
By only forbidding the creation of electrons into $\mathbf{I}$, the HBCI wavefunction will admit determinants with two or more holes in $\mathbf{I}$, allowing it to be systematically converged to CVS-FCI results.
For this reason, we only use the frozen creation restrictions in our CVS-HBCI calculations.

By performing the computation for the ground electronic state and saving its CI expansion, we can easily compute the one-body transition density matrices (1-TDMs) required for computing the transition dipole moment (see \cref{eq:transdip}), which is in turn used to compute the oscillator strengths.
The 1-TDM from the ground state ($\ket{\Psi_0}$) to a core-excited state ($\ket{\Psi_{\alpha}}$) is defined as
\begin{equation}
    \gamma^p_{q,\alpha\leftarrow0}=\braket{\Psi_{\alpha}|\hat{a}_p^{\dagger}\hat{a}_q|\Psi_0}=\sum_{\substack{I\in\alpha\\J\in0}}\braket{I|\hat{a}_p^{\dagger}\hat{a}_q|J}c_Ic_J.
\end{equation}
We have implemented an efficient algorithm to evaluate the 1-TDM between two HBCI states with different determinantal expansions.

We estimate the $\epsilon_1\rightarrow\epsilon_2$ HBCI energy limit by linear extrapolation.
Burton and Loos\cite{burton.2024.10.1063/5.0192458} justify this approach through the asymptotic relationship [eq.~(15) of their work], written in our notation as
\begin{equation}
\label{eq:hbci-linear-review}
E_{\mathrm{var}}^{(k)} \sim E_{\mathrm{exact}}^{(k)} - \Delta E_{\mathrm{PT2}}^{(k)}
\quad (\text{as } \Delta E_{\mathrm{PT2}}^{(k)} \to 0).
\end{equation}
Here, $E_{\mathrm{exact}}^{(k)}$ is the variational energy of state $k$ when $\epsilon_1=\epsilon_2$.
We compute HBCI energies at a series of decreasing variational thresholds and fit the variational energies linearly against the corresponding PT2 corrections, determining both the slope and intercept from the fit.
The intercept at zero PT2 correction gives the extrapolated energy.
The ground- and core-excited-state energies are extrapolated separately, and their differences give the excitation energies used in the benchmark.
For the core-excited states, the extrapolation estimates the energy limit within the chosen CVS space.
The perturbative threshold was fixed at $\epsilon_2=5\times 10^{-6}$ for computational tractability, as a result, it needs to be noted that the extrapolated results carry a residual error of this magnitude.
We note that semi-stochastic HBCI (SHCI) will allow us to use a much tighter $\epsilon_2$,\cite{sharma.2017.10.1021/acs.jctc.6b01028} and the development of a CVS-SHCI algorithm is ongoing.

\clearpage

\bibliography{ref}

\end{document}


\beginsupplement
\title{Supporting Information: Simulating X-ray transient absorption spectroscopy with EOM-DSRG: theory, near-exact benchmarks, and ultrafast dynamics}

\author{Shuhang Li}
\altaffiliation{Current address: Department of Chemistry, Columbia University, New York, New York 10027, United States}
\affiliation{Department of Chemistry and Cherry Emerson Center for Scientific Computation, Emory University, Atlanta, Georgia 30322, United States}
\author{Zijun Zhao}
\affiliation{Department of Chemistry and Cherry Emerson Center for Scientific Computation, Emory University, Atlanta, Georgia 30322, United States}
\author{Kevin Marin}
\affiliation{Department of Chemistry and Cherry Emerson Center for Scientific Computation, Emory University, Atlanta, Georgia 30322, United States}
\author{Francesco A. Evangelista}
\email{francesco.evangelista@emory.edu}
\affiliation{Department of Chemistry and Cherry Emerson Center for Scientific Computation, Emory University, Atlanta, Georgia 30322, United States}

\maketitle

\section{Choice of active space}

\begin{table}[!htb]
	\begin{center}
		\caption{The active space used in the CVS-EE-EOM-DSRG calculations for each molecule. The active space is specified by the number of core and active orbitals per irrep, listed in `Cotton ordering'.}
		\label{tab:active}
		\setlength{\extrarowheight}{2pt}
			\begin{tabular}{@{\extracolsep{20pt}}l*{2}{c}}
				\hline \hline 
				Molecule & Core &Active \\ \hline
				\ce{C2H2} & [1,0,0,0,0,1,0,0] & [3,0,1,1,0,3,1,1] \\
				\ce{C2H4} & [1,0,0,0,0,0,0,1] & [3,2,1,0,0,1,2,3] \\
				\ce{CH4} & [1,0,0,0] & [4,0,2,2] \\  
				\ce{CO} & [2,0,0,0] & [6,0,2,2] \\
				\ce{H2CO} & [2,0,0,0] & [7,0,2,3] \\
				\ce{H2O} & [1,0,0,0] & [5,0,2,3] \\
				\ce{N2} & [1,0,0,0,0,1,0,0] & [3,0,1,1,0,3,1,1] \\
				\hline \hline
			\end{tabular}
	\end{center}
\end{table}

\newpage

\section{Comparison with established methods and experiment}
\label{sec:experiment}

In this section, we benchmark the accuracy of the EOM-DSRG methods for a set of seven closed-shell, weakly correlated molecules at near-equilibrium geometries: \ce{C2H2}, \ce{C2H4}, \ce{CH4}, \ce{CO}, \ce{H2CO}, \ce{H2O}, and \ce{N2}.
All EOM-DSRG calculations employ the aug-cc-pCVTZ basis set, consistent with the MR-ADC and IH-FSMRCC studies.\cite{mazin.2023.10.1021/acs.jctc.3c00477, dutta.2014.10.1021/ct500285e}
The active spaces used in the EOM-DSRG calculations are provided in the Supporting Information.
The fc-EOM-CCSD results are taken from Ref.~\citenum{mazin.2023.10.1021/acs.jctc.3c00477}, where they were obtained using the fc-CVS approximation.

\begin{figure}[t]
\centering
\includegraphics[width=5in]{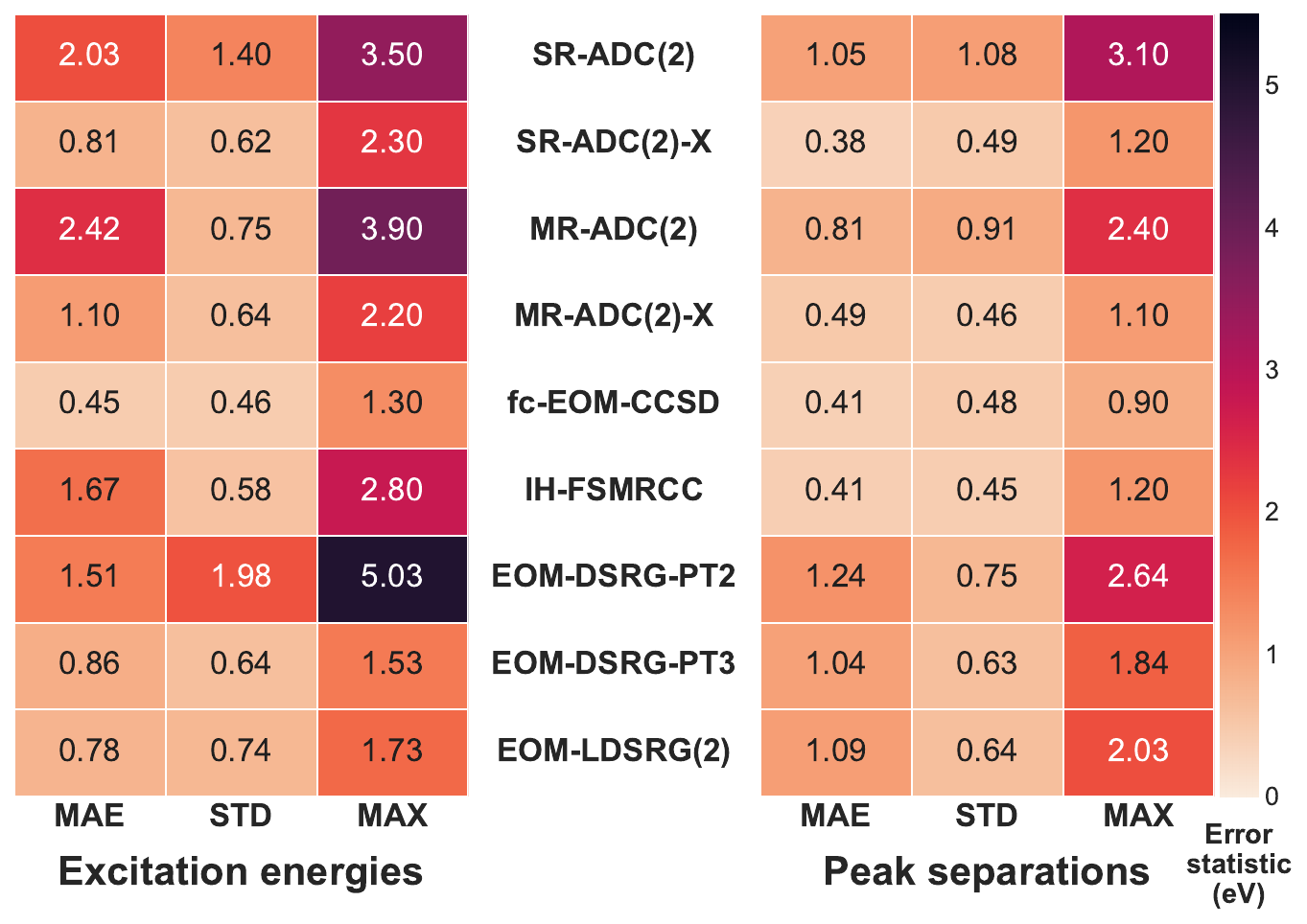} 
\caption{Summary statistics of the errors (w.r.t. experiment) of the excitation energies and peak separations computed with various methods. The mean absolute error (MAE), standard deviation (STD), and maximum absolute error (MAX) are shown for each method.}
\label{fig:tz_error}
\end{figure}

Summary error statistics for core-excitation energies are reported in \cref{fig:tz_error}.
Consistent with the HBCI benchmark, the higher-level EOM-DSRG approaches, EOM-DSRG-PT3 and EOM-LDSRG(2), perform well across the full set of core-excited states and exhibit similar error profiles.
EOM-DSRG-PT3 gives a MAE of 0.86 eV, a STD of 0.64 eV, and a MAX of 1.53 eV, while EOM-LDSRG(2) gives a slightly smaller MAE of 0.78 eV, a STD of 0.74 eV, and a MAX of 1.73 eV.
Among the multireference methods considered in this comparison, EOM-LDSRG(2) yields the smallest MAE, although its error distribution is broader than those of MR-ADC(2)-X and IH-FSMRCC, which have STDs of 0.64 and 0.58 eV, respectively.
In contrast, EOM-DSRG-PT2 is not reliable for this test set, giving a larger MAE of 1.51 eV, a STD of 1.98 eV, and a MAX of 5.03 eV.
The largest PT2 error occurs for the O K-edge $1s\rightarrow3p\,(2b_2)$ transition of \ce{H2O}, whose excitation energy is underestimated by 5.03 eV. 
For the same transition, PT3 and LDSRG(2) yield signed errors of $+0.56$ and $-0.33$ eV, respectively. 
A similar improvement is observed for the other two water transitions. 
The substantial reduction in error obtained within the same active space suggests that the treatment of dynamical correlation is an important contributor to the poor PT2 performance, although effects associated with active-space limitations cannot be excluded from these energy comparisons alone.

We next examine peak splittings.
For SR-ADC(2)-X, MR-ADC(2)-X, fc-EOM-CCSD, and IH-FSMRCC, the PS errors are relatively similar, with MAE, STD, and MAX values in the ranges of $0.38$--$0.49$ eV, $0.45$--$0.49$ eV, and $0.90$--$1.20$ eV, respectively.
In contrast, all EOM-DSRG methods show larger PS errors, with MAE, STD, and MAX values in the ranges of $1.04$--$1.24$ eV, $0.63$--$0.75$ eV, and $1.84$--$2.64$ eV, respectively.
Similarly large PS errors are also observed for SR-ADC(2) and MR-ADC(2).

The relatively large PS errors observed for EOM-DSRG are consistent with the HBCI benchmark discussed in the main text.
However, IH-FSMRCC gives smaller PS errors in the present comparison.
This difference should not be overinterpreted, because all calculations considered here are based on vertical excitation energies with finite basis sets and do not include vibronic or relativistic effects.
Therefore, agreement with experimental PSs may partly reflect error cancellation, and similar cancellations may also affect the performance of other methods.
For all methods, the largest PS errors are concentrated primarily in the core-excited states of \ce{CO}, \ce{H2CO}, and \ce{N2}, and a more detailed analysis of these systems will be valuable in future work.

Overall, the present benchmark supports the same conclusion as the HBCI benchmark presented in the main text: EOM-DSRG can provide accurate core-excitation energies, especially at the EOM-DSRG-PT3 and EOM-LDSRG(2) levels, but its PS errors are relatively larger.
As shown in the main text, highly accurate PSs are not always essential, and EOM-DSRG potential energy surfaces can already predict and explain important features of ultrafast dynamics.

\bibliography{ref}